%% file: main.tex
\documentclass[11pt]{article}
\usepackage[a4paper,margin=1.9cm]{geometry}
\usepackage{iftex}
\ifPDFTeX
  \usepackage[T1]{fontenc}
  \usepackage{newtxtext,newtxmath}
\else
  \usepackage{amsmath}
  \usepackage{fontspec}
  \usepackage{unicode-math}
\fi
\usepackage{graphicx}
\usepackage{booktabs}
\usepackage{array}
\usepackage{longtable}
\usepackage[numbers,sort&compress]{natbib}
\usepackage[font=small,labelfont=bf]{caption}
\usepackage[compact]{titlesec}%
\usepackage{xcolor}
\usepackage{multicol}
\usepackage{float}%
\usepackage{placeins}%
\usepackage{needspace}%
\usepackage{xurl}%
\usepackage[hidelinks]{hyperref}
\graphicspath{{figures/}}
\makeatletter
\def\bstctlcite{\@ifnextchar[{\@bstctlcite}{\@bstctlcite[@auxout]}}
\def\@bstctlcite[#1]#2{\@bsphack\@for\@citeb:=#2\do{\edef\@citeb{\expandafter\@firstofone\@citeb}%
  \if@filesw\immediate\write\csname #1\endcsname{\string\citation{\@citeb}}\fi}\@esphack}
\makeatother

\title{Fusing Foundation-Model Imaging Features and Radiology Reports for Five-Year Chronic Disease Prediction}
\author{Shima Javanmardi\textsuperscript{1}, {Marco Spruit}\textsuperscript{1,2}\\[4pt]
\small \textsuperscript{1}Leiden Institute of Advanced Computer Science, Faculty of Science, Leiden, The Netherlands\\
\small \textsuperscript{2} Department of Public Health and Primary Care, Leiden University Medical Center, Leiden, The Netherlands\\
}

\begin{document}
\bstctlcite{IEEEexample:BSTcontrol}
\maketitle

\input{sections/00_abstract}

\input{sections/01_introduction}

\input{sections/02_related_work}
\input{sections/03_methods}

\input{sections/04_results}
\input{sections/05_discussion}
\input{sections/06_conclusion}
\input{sections/07_declarations}

\renewcommand{\bibsection}{\section*{References}}
\begingroup
\footnotesize
\raggedright
\setlength{\bibsep}{0pt plus 0.3pt}
\setlength{\columnsep}{14pt}
\begin{multicols}{2}
\bibliographystyle{IEEEtran}
\bibliography{IEEEtran_ctl,refs}
\end{multicols}
\endgroup

\input{sections/08_supplement}

\end{document}

%% file: sections/00_abstract.tex
\begin{abstract}
Routine abdominal computed tomography (CT) scans provide more than anatomical information; their accompanying radiology reports also contain valuable clinical insights that may contribute to predicting future disease. However, current CT foundation models, including Merlin, primarily rely on imaging data, potentially overlooking complementary information available in these reports. In this study, we investigated whether the integration of radiology reports with CT images could improve the prediction of the onset of the five-year disease in six chronic conditions: cardiovascular disease, ischaemic heart disease, hypertension, diabetes, chronic kidney disease, and osteoporosis. Using the publicly available Merlin dataset, we developed and evaluated multimodal fusion models combining frozen image and report embeddings, demographic information (age and sex), organ volumes, and findings extracted using a local language model. The models were trained using 656 five-year training scans or the complete set of 10,519 labeled scans and evaluated on 1,243 independent test scans. Our results demonstrated that incorporating radiology reports consistently improved predictive performance, increasing mean AUROC by 0.014 and 0.018 across the evaluated settings. Importantly, these improvements remained significant even after masking diagnosis-related terms from the reports, suggesting that radiological descriptions contain prognostic information beyond explicit diagnostic references. With the full training dataset, our selected multimodal model achieved an AUROC of 0.841, outperforming the released Merlin checkpoint (0.808) by 0.033 (95\% CI: 0.020–0.048), while also demonstrating improved calibration and greater net benefit. Overall, our findings demonstrate that radiology reports offer complementary prognostic information that can enhance the predictive capabilities of CT foundation models. As these reports are routinely generated alongside clinical imaging, their integration represents a practical and readily accessible opportunity to advance multimodal AI for long-term chronic disease risk prediction.
\end{abstract}


%% file: sections/01_introduction.tex
\section{Introduction}
\label{sec:intro}

Abdominal computed tomography (CT) is performed for many reasons, and each scan holds information about organs
that were not the reason for the examination. Using that information to estimate a patient's risk of future
disease, without extra imaging or cost, is known as opportunistic screening~\cite{pickhardt2022review}. Automated
CT measurements already predict cardiovascular events and death years ahead~\cite{pickhardt2020lancet}. Deep
networks have carried the idea to other outcomes and modalities~\cite{lu2019mortality,mikhael2023sybil}.

Foundation models for 3D CT make this approach broadly available. One of them, Merlin, was trained on 15,331
abdominal CT scans with their reports and diagnosis codes. Among its adapted tasks is the prediction of which of
six chronic diseases a patient will develop within five years, with a mean area under the receiver operating
characteristic curve (AUROC) of 0.757~\cite{blankemeier2026merlin}. The report shapes the image encoder during
pretraining and is then discarded, although a radiologist's description exists for almost every scan. The
five-year task was also evaluated with AUROC alone, without the calibration, clinical-utility, subgroup and
robustness analyses expected for clinical prediction models~\cite{collins2024tripodai}.

In this research, We asked whether the report adds prognostic information beyond a strong foundation-model image representation.
Two further questions were whether neural fusion outperforms classical fusion at different amounts of training
data, and how models on frozen features compare with the fine-tuned released Merlin model on identical scans.

%% file: sections/02_related_work.tex
\section{Related Work}
\label{sec:related}

\subsection{Opportunistic Prediction From Routine Imaging}
Automated CT measures of aortic calcification, muscle, fat, liver and bone predicted cardiovascular events and death
better than clinical scores~\cite{pickhardt2020lancet}. Routine CT holds such information beyond the reason for
the scan~\cite{pickhardt2022review}, and similar biomarkers anticipate hip fracture~\cite{liu2024hip} and
diabetes~\cite{tallam2022dm}. Networks that read the whole image estimate long-term
mortality~\cite{lu2019mortality} and diabetes~\cite{pyrros2023dm} from chest radiographs. Sybil predicts future lung
cancer from low-dose CT~\cite{mikhael2023sybil}, and RETFound predicts systemic disease from retinal
images~\cite{zhou2023retfound}. Closest to our setting, Zambrano Chaves et~al.\ combined an abdominal CT slice with
structured record data to predict IHD~\cite{zambrano2023ihd}, and Blankemeier et~al.\ predicted incident chronic
diseases from abdominal CT~\cite{blankemeier2022opportunistic}, the task behind Merlin's five-year evaluation. Most
of these studies use images, image-derived measurements or structured clinical data. Report text has been combined
with CT radiomics for pancreatic cancer~\cite{le2025pdacreports}.

\subsection{3D CT Foundation Models}
CT-CLIP carried contrastive image--text pretraining~\cite{radford2021clip} over to volumetric chest CT and its
reports~\cite{hamamci2026ctclip}. Merlin adds diagnosis codes for abdominal CT~\cite{blankemeier2026merlin}, and
RadFM~\cite{wu2025radfm}, CT-FM~\cite{pai2025ctfm}, M3FM~\cite{niu2025m3fm} and Pillar-0~\cite{agrawal2025pillar0}
extend the idea to other data and tasks. Such models are adapted either by fine-tuning or by a linear head on frozen
features, and fine-tuning is not always better~\cite{kumar2022finetuning}. On Merlin's five-year test set, the
GreenRFM preprint reports a mean AUROC of 0.759 after fine-tuning and 0.753 with a linear
probe~\cite{li2026greenrfm}. In Merlin and GreenRFM alike, the report shapes the encoder during pretraining and is
then discarded.

\subsection{Multimodal Fusion and Language Models for Reports}
Huang et~al.\ describe the fusion of imaging with non-imaging data as early, joint or late~\cite{huang2020review}.
Most applications pair images with structured clinical data~\cite{huang2020pe,soenksen2022haim,huang2023inspect}.
A gated multimodal unit weighs each input per feature~\cite{arevalo2017gmu}. Large language models can turn
free-text reports into structured data, increasingly with open-weight models run on
site~\cite{adams2023gpt4,leguellec2024llm,woznicki2024onprem,reichenpfader2024review}. Such studies measure how
accurately the findings are extracted, not whether they help to predict future disease.

\subsection{Positioning}
We found no study that used the radiology report as a prediction-time input together with a 3D CT foundation model
to predict incident disease years ahead. Among the closest, Le et~al.\ combined report text with CT radiomics to
estimate the time to a future pancreatic cancer diagnosis in patients who all developed the
cancer~\cite{le2025pdacreports}. M3FM pairs a 3D CT foundation model with clinical text, not the report, for
multi-year lung cancer and cardiovascular mortality risk~\cite{niu2025m3fm}. Lin et~al.\ added report text to chest
radiographs for short-term intensive-care mortality~\cite{lin2024icu}. Nor did we find a study that re-ran the
released Merlin five-year checkpoint on the public test split for which its result was published.

%% file: sections/03_methods.tex
\section{Materials and Methods}
\label{sec:methods}

\begin{figure}[!t]
\centering
\includegraphics[width=\textwidth]{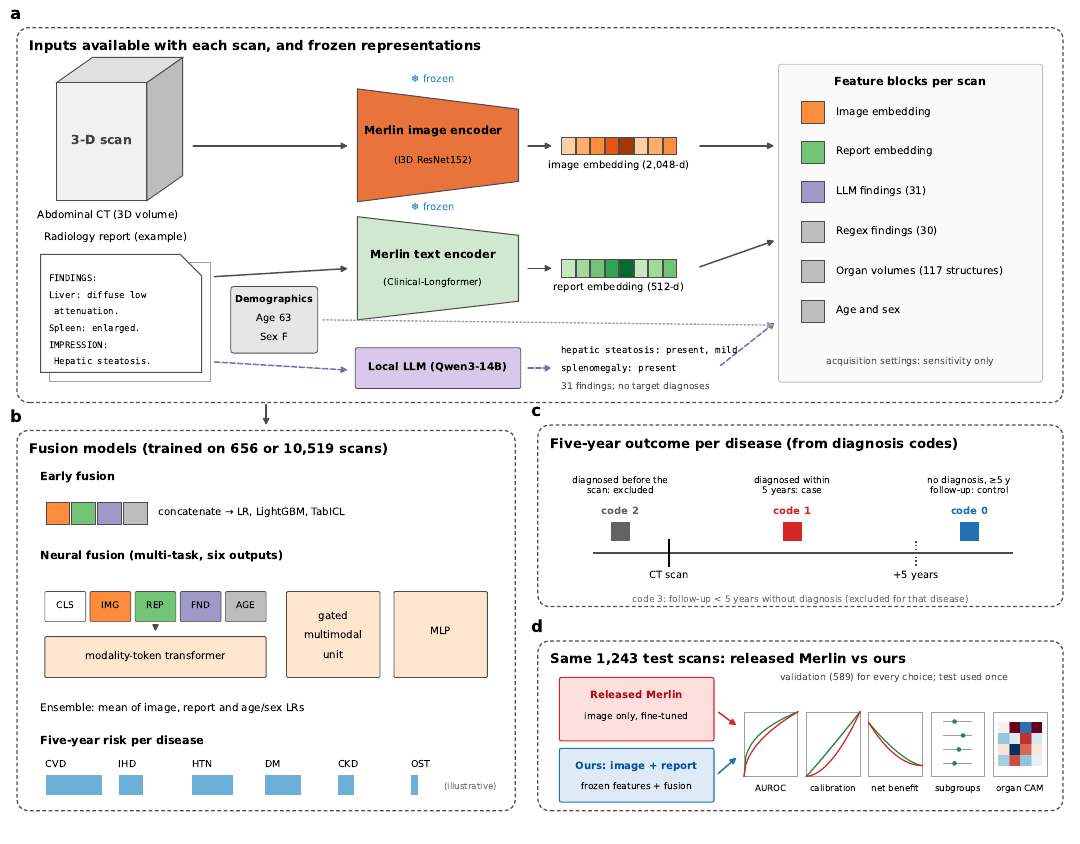}
\caption{Pipeline of this study, steps (a)--(d) as in Section~\ref{sec:methods}. Dashed arrows: LLM findings,
which exist for the five-year cohort only. The report excerpt and demographics are illustrative. CAM: class
activation map; LLM: large language model; LR: logistic regression; MLP: multilayer perceptron.}
\label{fig:pipeline}
\end{figure}

Fig.~\ref{fig:pipeline} gives an overview. Merlin's frozen encoders first turn each CT volume and its report into
feature vectors, to which we add language-model findings, regex findings, organ volumes, and age and sex (step a,
Section~\ref{sec:features}). Classical and neural models then fuse these features into six five-year risks (step b,
Section~\ref{sec:models}). Onset within five years is defined from diagnosis codes relative to the scan date
(step c, Section~\ref{sec:data}). All choices were made on validation data before the selected models and the
released checkpoint were scored once on the same test scans (step d, Sections~\ref{s:03-comparator}
and~\ref{s:03-evaluation}).

\subsection{Data and Outcome}
\label{sec:data}
The public Merlin dataset~\cite{blankemeier2026merlin} contains abdominal CT examinations performed at Stanford
between December 2012 and October 2018, together with their reports, demographics and diagnosis-derived labels. We
excluded two of the 25,489 unique scans because their report texts conflicted. For each disease, a scan is coded 1
(first diagnosis within five years), 0 (no diagnosis, at least five years of follow-up), 2 (diagnosed before the
scan) or 3 (shorter follow-up without diagnosis). As in the original work, each disease is evaluated on code~1
against code~0~\cite{blankemeier2026merlin}. The six diseases, chosen for their prevalence and the benefit of early
intervention, are cardiovascular disease (CVD), ischaemic heart disease (IHD), hypertension (HTN), diabetes
mellitus (DM), chronic kidney disease (CKD) and osteoporosis (OST).

The released five-year split has 656 training, 589 validation and 1,243 test scans, all held out from Merlin's
pretraining (Table~\ref{tab:cohort}; Supplementary Fig.~\ref{fig:s_flow}). Every model was trained twice, once on
the 656 training scans used for the published model and once on all 10,519 labelled scans. The larger set adds
9,863 scans from Merlin's pretraining splits. With the released labels, the 656 scans give 320--458 evaluable
training scans per disease, against 404--527 in the paper, so the labels are not identical to those used there.
Only the added scans were seen by the encoders during pretraining. According to the Merlin Plus patient
identifiers~\cite{bassi2026merlinplus}, no test patient appears in a training or validation scan.

\input{generated/tab_cohort}

\subsection{Frozen Representations}
\label{sec:features}
The image representation is the 2,048-dimensional pooled output of Merlin's I3D-inflated ResNet152
encoder~\cite{carreira2017i3d,he2016resnet}. The released embeddings matched our own run of the encoder on 1,832
scans (median cosine similarity 0.999999). For the report we applied Merlin's text encoder, a
Clinical-Longformer~\cite{li2023longformer}, to the full text (512 dimensions). Qwen3-14B~\cite{qwen2025qwen3}, run
locally, extracted 31 imaging findings with status and severity (Supplementary Table~\ref{tab:s_schema}), excluding
the six target diagnoses, and 99.92\% of its outputs for the 2,488 cohort reports were valid. The remaining inputs
were the dataset's 30 regex-derived findings, volumes of 117 structures from the released TotalSegmentator
masks~\cite{wasserthal2023totalseg}, and age and sex (Supplementary Table~\ref{tab:input_defs}). Race served only
to define subgroups. Acquisition parameters entered only a sensitivity analysis, because they may encode the
hospital workflow rather than the patient.

\subsection{Prediction Models}
\label{sec:models}
Six model families were trained on each input combination, with all preprocessing fitted on the training scans.
Logistic regression (LR), LightGBM~\cite{ke2017lightgbm} and the tabular foundation model
TabICL~\cite{qu2025tabicl} were fitted per disease, the last two on embeddings reduced by principal component
analysis. The three multi-task neural models are a multilayer perceptron (MLP), a modality-token
transformer~\cite{vaswani2017attention} and a gated multimodal unit (GMU)~\cite{arevalo2017gmu}. They share a binary
cross-entropy loss that masks codes~2 and~3 and stop early on validation. Ensembles averaged the single-input LRs
(image, report, age/sex) or all families, and a stacked LR combined the single-input models. Stochastic models were
averaged over five seeds (TabICL three; Supplementary Table~\ref{tab:s_hyper}). TabICL with the 10,519 training scans was run on a single NVIDIA RTX A6000 GPU (48 GB).

Keeping the best configuration per family and input on validation left 231 models. In each training set,
the model with the highest validation mean AUROC became the \emph{selected} model. Models with acquisition
parameters or ablated reports could not be selected.

\subsection{Comparator}
\label{s:03-comparator}
The released checkpoint (\texttt{Merlin(FiveYearPred=True)})~\cite{blankemeier2026merlin} is the image encoder
fine-tuned end to end with a linear six-output head, and it uses no report. We ran it with Merlin's preprocessing on
the test and validation scans and scored it exactly like our models. Its score differed from the published one, so
we also recomputed it for all 720 assignments of its outputs to the diseases and under alternative label rules.

\subsection{Evaluation}
\label{s:03-evaluation}
The primary metric is the AUROC per disease on its evaluable test scans, averaged over the six diseases.
Table~\ref{tab:metrics_explained} explains all metrics. Confidence intervals (95\%) come from 1,000 bootstrap
resamples of test scans. Two models were compared on the same resamples and, per disease, with DeLong's
test~\cite{delong1988} and Holm's correction~\cite{holm1979}. The bootstrap of the expected calibration error was
biased upwards, so calibration comparisons rest on the slope, Brier score and log-loss. Two comparisons were
confirmatory, image + report + age/sex against image only (LR) and each selected model against the released
checkpoint. All others are exploratory.

\input{sections/table_metrics_explained}

For robustness we analysed subgroups by sex, age, race, vendor and contrast~\cite{seyyedkalantari2021}, using
diseases with at least ten cases and ten non-cases. We also ran sensitivity analyses on reduced test sets and a
vendor shift, training on the other vendor only or on a same-size mix of both. To test
for leakage, we masked every mention of the six diagnoses (57 mentions in 38 cohort reports) and of osteopenia, also
in a position-free TF-IDF representation, and removed the impression. Interpretability rests on age- and
sex-adjusted odds ratios between each LLM finding and onset in training and validation scans, with
Benjamini--Hochberg correction~\cite{benjamini1995fdr}, and on exact class activation maps~\cite{zhou2016cam},
summarised as the enrichment of image evidence per organ group.

This study is reported in accordance with the TRIPOD+AI statement for clinical prediction models that use
regression or machine learning methods~\cite{collins2024tripodai}.

%% file: generated/tab_cohort.tex
\begin{table}[!htb]
\caption{Cohort characteristics of the released five-year splits (percentages of scans). The larger training set of 10,519 scans is described in Supplementary Table~\ref{tab:s_cohort}.}
\label{tab:cohort}
\centering
\scriptsize
\setlength{\tabcolsep}{3pt}
\begin{tabular}{@{}l rrr@{}}
\toprule
& Train & Validation & Test \\
\midrule
Scans & 656 & 589 & 1,243 \\
Patients\textsuperscript{a} & 438 & 434 & 864 \\
Age, mean (SD), y & 56.2 (18.7) & 54.1 (18.5) & 54.1 (18.3) \\
Female & 400 (61.0\%) & 361 (61.3\%) & 714 (57.4\%) \\
White & 334 (50.9\%) & 304 (51.6\%) & 629 (50.6\%) \\
Asian & 63 (9.6\%) & 69 (11.7\%) & 184 (14.8\%) \\
Black & 61 (9.3\%) & 22 (3.7\%) & 65 (5.2\%) \\
Contrast-enhanced & 622 (94.8\%) & 566 (96.1\%) & 1,185 (95.3\%) \\
GE scanner & 411 (62.7\%) & 368 (62.5\%) & 753 (60.6\%) \\
\midrule
\multicolumn{4}{@{}l}{\emph{Five-year onset: cases/evaluable (\%)}} \\
CVD & 159/437 (36.4\%) & 103/418 (24.6\%) & 253/864 (29.3\%) \\
IHD & 99/454 (21.8\%) & 75/432 (17.4\%) & 176/887 (19.8\%) \\
HTN & 107/320 (33.4\%) & 100/307 (32.6\%) & 182/609 (29.9\%) \\
DM & 63/390 (16.2\%) & 60/378 (15.9\%) & 131/772 (17.0\%) \\
CKD & 97/458 (21.2\%) & 58/412 (14.1\%) & 140/863 (16.2\%) \\
OST & 59/449 (13.1\%) & 53/412 (12.9\%) & 79/840 (9.4\%) \\
\bottomrule
\end{tabular}
\par\vspace{2pt}\parbox{\columnwidth}{\scriptsize \textsuperscript{a}Counted from Merlin Plus patient identifiers (not available for every scan). Evaluable: code 0 (no onset, $\geq$5 years of follow-up) or code 1 (onset within 5 years); prevalent (code 2) and censored (code 3) scans are excluded for that disease only. }
\end{table}

%% file: sections/table_metrics_explained.tex
\begin{table}[!htb]
\caption{Evaluation metrics. Each is computed per disease on its evaluable test scans (code 0 or 1) and averaged
over the six diseases; thresholds are always chosen on the validation split.}
\label{tab:metrics_explained}
\centering
\scriptsize
\setlength{\tabcolsep}{4pt}
\begin{tabular}{@{}>{\raggedright\arraybackslash}p{3.6cm}>{\raggedright\arraybackslash}p{13.2cm}@{}}
\toprule
Metric & Definition and reading \\
\midrule
\multicolumn{2}{@{}l}{\emph{Discrimination}} \\
AUROC & Probability that a patient who develops the disease receives a higher predicted risk than one who does not
(0.5 = chance, 1 = perfect). Primary metric. \\
Partial AUROC & AUROC restricted to false-positive rates up to 0.2, the range relevant for screening, standardised to
the same scale~\cite{mcclish1989pauc}. \\
AUPRC & Area under the precision--recall curve: how precise the flagged patients are across thresholds (chance =
prevalence). \\
\multicolumn{2}{@{}l}{\emph{Predicted probabilities}} \\
Brier score, log-loss & Squared error and negative log-likelihood of the predicted risks; lower is better. \\
ECE & Expected calibration error: mean absolute gap between predicted risk and observed incidence over ten
equal-width risk bins, weighted by bin size (0 = perfect). \\
Calibration slope & Slope of a logistic regression of the outcome on the logit of the predicted
risk~\cite{vancalster2019calibration}: 1 = ideal; above 1, predictions too compressed; below 1, too extreme. \\
Observed/expected ratio & Observed cases divided by the sum of predicted risks (1 = ideal); used for subgroups. \\
\multicolumn{2}{@{}l}{\emph{Decision at a threshold}} \\
Sensitivity, specificity, PPV, NPV & Share of future cases flagged; of patients without onset not flagged; of flagged
patients who develop the disease; of unflagged patients who do not. Threshold: Youden's index on
validation~\cite{youden1950}. \\
Accuracy, balanced accuracy, F1, MCC & Single-number summaries of the yes/no decision; balanced accuracy, F1 and the
Matthews correlation coefficient ($-1$ to 1) are less affected by class imbalance than accuracy. \\
Sensitivity at 90\% specificity & Sensitivity at the threshold that gives 90\% specificity on validation (and
specificity at 90\% sensitivity). \\
Net benefit & $\mathrm{TP}/N - \mathrm{FP}/N \cdot p_t/(1-p_t)$ at risk threshold $p_t$~\cite{vickers2006dca}: true
cases found minus false alarms weighted by the threshold, compared with treating everyone or no one. \\
\multicolumn{2}{@{}l}{\emph{Statistics and interpretation}} \\
95\% CI, paired difference & Percentile interval over 1,000 bootstrap resamples of test scans; two models are
compared on the same resamples, and a difference whose interval excludes 0 is significant. \\
DeLong--Holm, FDR & Per-disease test of two correlated AUROCs~\cite{delong1988} with Holm correction over the six
diseases~\cite{holm1979}; Benjamini--Hochberg $q$ for many association tests~\cite{benjamini1995fdr}. \\
SMD & Standardised difference: group difference divided by the pooled standard deviation; below 0.1, negligible. \\
Odds ratio, CAM enrichment & Age- and sex-adjusted odds of onset with versus without a report finding; share of
class-activation evidence in an organ group divided by its share of the scan volume~\cite{zhou2016cam} (above 1:
more evidence than size alone). \\
\bottomrule
\end{tabular}
\end{table}

%% file: sections/04_results.tex
\section{Results}
\label{sec:results}

\subsection{Cohort}
\label{s:04-cohort}
Per disease, 609 to 887 test scans were evaluable, with 79 (OST) to 253 (CVD) cases of five-year onset
(Table~\ref{tab:cohort}; Supplementary Figs.~\ref{fig:s_flow} and~\ref{fig:labels}). Exclusions differed by
disease. In the test split, 501 of the 1,243 scans had HTN before the scan, and 315 were censored for OST. The
five-year subset resembled the rest of the dataset (all standardised differences below 0.1; Supplementary
Table~\ref{tab:s_cohort}). We use the six-disease mean AUROC as the main summary because the outcomes overlap. Of the
176 test patients who developed IHD, 144 (82\%) also developed CVD, and the six predicted risks of our model trained
on 10,519 scans were correlated (Pearson 0.70 to 0.99).

\subsection{Comparison With the Published and Released Merlin Models}
\label{sec:res_comparison}
\begin{figure}[!t]
\centering
\includegraphics[width=0.56\textwidth]{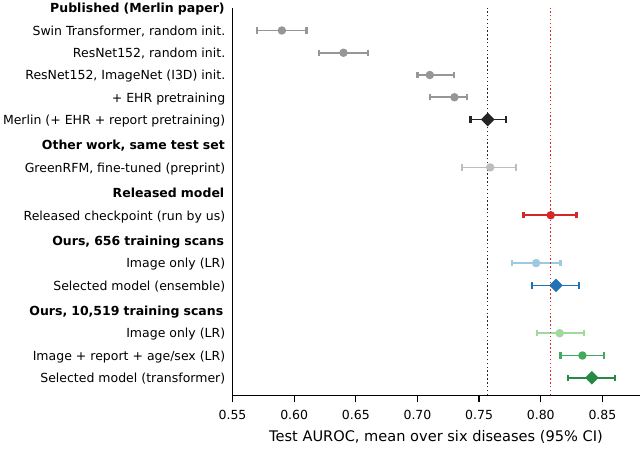}
\caption{Mean test AUROC over the six diseases (95\% CI). Published values come from the Merlin
paper~\cite{blankemeier2026merlin} and GreenRFM~\cite{li2026greenrfm}, which used the same test set. We scored all
other models on the same 1,243 scans. Dotted lines: published Merlin (black) and the released checkpoint re-scored
by us (red). Diamonds: published Merlin and our validation-selected models. LR: logistic regression.}
\label{fig:comparison}
\end{figure}

The released checkpoint reached a mean test AUROC of 0.808 [0.786, 0.829], 0.051 above the published 0.757
[0.743, 0.772] for the same test scans (Table~\ref{tab:comparison}, Fig.~\ref{fig:comparison}). Its documented
output order was close to the best of all 720 orders (0.808 against at most 0.809). Counting censored scans as
negatives brought the released model (0.740) and our image-only LR (0.735) close to the published value
(Supplementary Table~\ref{tab:s_diag}), which points to a difference in evaluation protocol or labels rather than an
error on our side.

With the 656 five-year training scans, an LR on the frozen image embedding came close to the fine-tuned model
($-0.012$ [$-0.028$, $+0.004$]) but was significantly worse for HTN and CKD (Supplementary
Table~\ref{tab:s_perdisease}). The selected model, the mean of LRs on the image, the report and age/sex, tied with
the released model (0.812 [0.793, 0.831]; $+0.004$ [$-0.011$, $+0.020$]).

\begin{figure}[!t]
\centering
\includegraphics[width=0.92\textwidth]{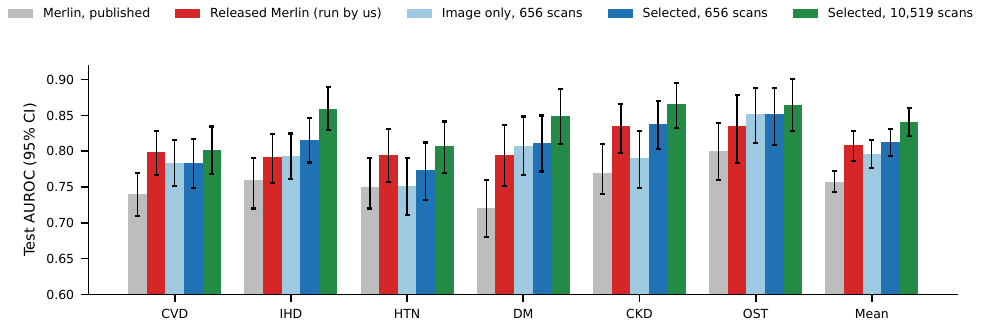}
\caption{Per-disease and mean test AUROC (95\% CI) of the published Merlin model, the released checkpoint run by us,
and our image-only and validation-selected models trained on 656 or 10,519 scans.}
\label{fig:perdisease}
\end{figure}

Trained on 10,519 scans, the selected model was a modality-token transformer on all inputs. It reached 0.841
[0.822, 0.860], $+0.033$ [$+0.020$, $+0.048$] above the released model, with significant gains for IHD ($+0.068$),
DM ($+0.054$) and CKD ($+0.031$) after Holm correction. For every disease it had the highest AUROC of all models in
Fig.~\ref{fig:perdisease} (0.802 to 0.866). All 31 models in this setting that combined image and report were significantly better than the released model ($+0.019$ to $+0.043$). The best test scores (0.822 and 0.851, means of all
families) were not the validation choices.

\input{generated/tab_comparison}

\subsection{Calibration and Clinical Utility}
\label{s:04-calibration-and-clinical-utility}
\begin{figure}[!t]
\centering
\includegraphics[width=0.94\textwidth]{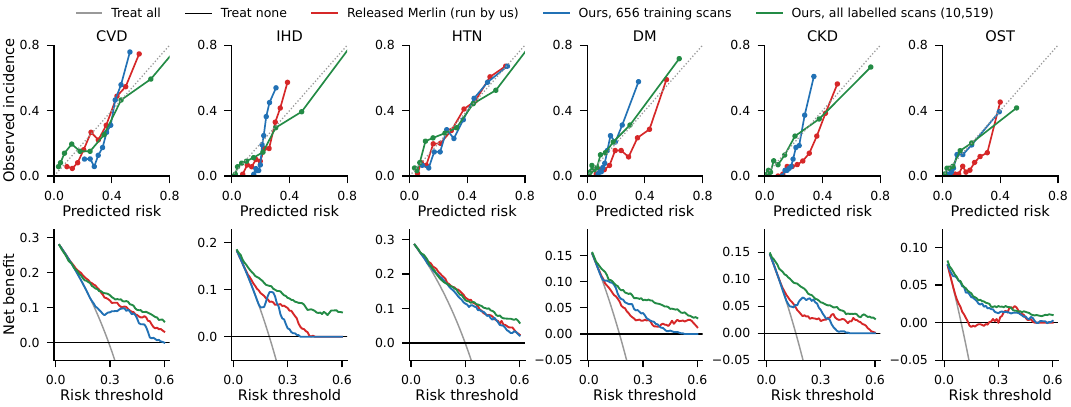}
\caption{Calibration curves (top; test scans grouped by decile of predicted risk, diagonal = perfect calibration)
and decision curves (bottom; net benefit across risk thresholds, grey = treat all, black = treat none). Red:
released Merlin. Blue and green: our validation-selected models trained on 656 and 10,519 scans.}
\label{fig:calibration}
\end{figure}

The model trained on 10,519 scans was better calibrated than the released checkpoint (Table~\ref{tab:metrics},
Fig.~\ref{fig:calibration}). Its calibration slope was 0.93 [0.86, 1.03] against 1.85 [1.66, 2.07], with a lower
Brier score ($-0.020$ [$-0.025$, $-0.015$]) and log-loss ($-0.062$ [$-0.075$, $-0.048$]). AUPRC was higher
($+0.087$ [$+0.054$, $+0.121$]), and so was net benefit at all three thresholds, for example $+0.023$ [$+0.016$,
$+0.030$] at 20\%. Of 17 metrics with a paired CI, the model was better on 14 and worse only on specificity at 90\%
sensitivity.

At its validation-chosen threshold the released model flagged the most patients. It had the highest sensitivity
(0.786) but the lowest specificity (0.653), and it over-predicted risk for DM, CKD and OST. The 656-scan model gave
compressed predictions (slope 2.62 [2.39, 2.88]) and did not differ from the released model in AUROC, AUPRC or net
benefit. Supplementary Figs.~\ref{fig:allmetrics} and~\ref{fig:roc} show all eighteen metrics and the ROC curves.

\input{generated/tab_metrics}

\subsection{What the Report Adds}
\label{s:04-what-the-report-adds}
In the pre-specified comparison, adding the report and age/sex to the image improved LR by $+0.014$ [$+0.009$,
$+0.019$] with 656 training scans and by $+0.018$ [$+0.011$, $+0.026$] with 10,519. The gains were significant for
four and five of the six diseases (Table~\ref{tab:inputs}). Age and sex alone added nothing, and the report alone was
about as informative as the image. Once image and report were used, regex findings, LLM findings, organ volumes and
acquisition parameters changed the mean AUROC of LR by at most 0.002, and that of all families by $-0.012$ to
$+0.004$. On their own, the 31 LLM findings (0.654--0.669) carried far less signal than the report embedding
(0.744--0.791).

Masking the target diagnoses changed no model by more than 0.0004, also with TF-IDF (Supplementary
Table~\ref{tab:s_leakage}). Removing the impression cost the neural models and the selected ensemble at most
0.0018. The single LR lost 0.0115, and its gain over the image was then no longer significant ($+0.003$ [$-0.004$,
$+0.009$]).

\input{generated/tab_inputs}

\subsection{Model Families and Training-Set Size}
\label{s:04-model-families-and-training-set-size}
\begin{figure}[!t]
\centering
\includegraphics[width=0.86\textwidth]{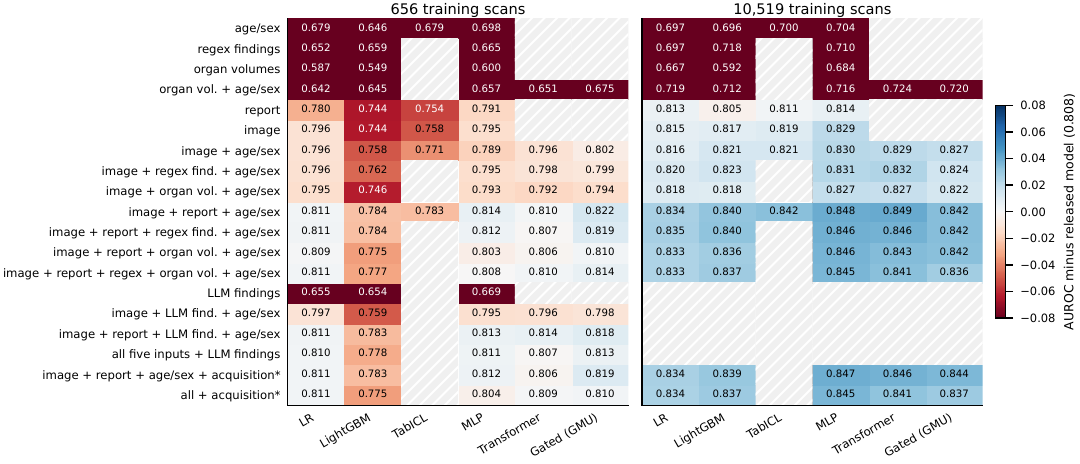}
\caption{Mean test AUROC for every model family (columns) and input combination (rows), trained on 656 (left) or
10,519 (right) scans. Blue: better than the released Merlin checkpoint; red: worse. Hatched: not trained
(transformer and GMU need two or more inputs, TabICL ran on core inputs only, LLM findings exist only with 656
scans). *Sensitivity analysis only.}
\label{fig:heatmap}
\end{figure}

With 656 training scans, neural fusion did not beat LR on image + report + age/sex (0.810--0.822 against
0.811), and LightGBM and TabICL were weaker (0.784 and 0.783). Every family improved with 10,519 scans. The MLP and
transformer led (0.848 and 0.849), followed by the GMU and TabICL (both 0.842), LightGBM (0.840) and LR (0.834;
Fig.~\ref{fig:heatmap}). TabICL gained the most, rising from 0.783 to 0.842. With 656 scans the neural models peaked within the first six epochs and then overfitted, but
early stopping kept their test AUROC within 0.004 of the best epoch (Supplementary Table~\ref{tab:s_overfit}). With
10,519 scans the MLP and transformer kept improving for 11 and 20 epochs (Supplementary Fig.~\ref{fig:learning}).

\subsection{Robustness and Fairness}
\label{s:04-robustness-and-fairness}
The 10,519-scan model matched or exceeded the released model in all 13 subgroups of sex, age, race, vendor and
contrast, significantly in 9 (Supplementary Table~\ref{tab:s_subgroups}). It showed no difference by sex. Every
model, the released one included, did worst in patients aged 65 or older and on GE scans. Excluding children, scans
with missing age or sex, or unenhanced scans changed the mean AUROC by at most 0.008 and never the ranking of models
(Supplementary Table~\ref{tab:s_sens}). A vendor unseen in training cost 0.006--0.037 AUROC with 656 scans
(significant for 7 of 8 models) and 0.001--0.026 with 10,519 scans (4 of 8; Supplementary Table~\ref{tab:s_vendor}).

\subsection{Interpretability}
\label{s:04-interpretability}
After FDR correction, 23 of 186 finding--disease pairs were associated with onset (Supplementary
Table~\ref{tab:s_assoc}). They include hepatic steatosis with DM (odds ratio 2.4 [1.5, 3.9]), osteopenia with OST
(3.7 [2.0, 6.9]) and renal atrophy with CKD (3.2 [1.6, 6.7]). Splenomegaly was associated with five diseases, which
may reflect general illness.

\begin{figure}[!t]
\centering
\includegraphics[width=0.86\textwidth]{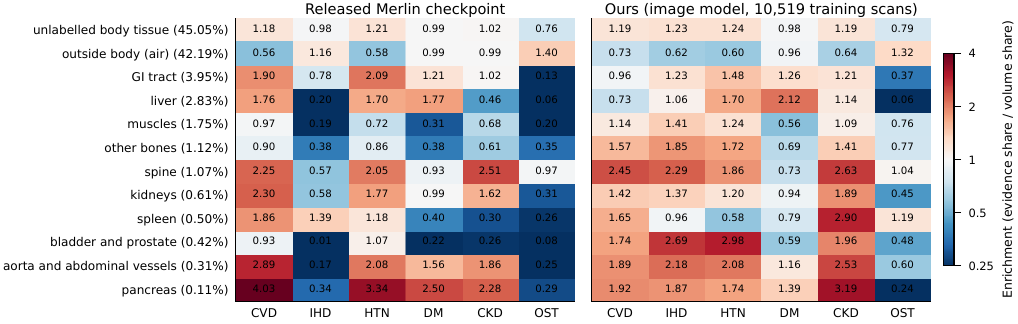}
\caption{Organ enrichment of exact class activation map evidence on the test set, i.e.\ the share of positive
evidence in an organ group divided by its share of the scan volume (red $>1$, blue $<1$), for patients who developed
each disease (CVD 234, IHD 160, HTN 167, DM 118, CKD 137, OST 73). Volume shares are in parentheses. Feature-map
cells are about $4.8\times4.8\times9.6$\,cm, so attribution to small organs is coarse.}
\label{fig:saliency}
\end{figure}

In the 595 test patients who developed at least one disease, our image model concentrated evidence in the liver for
DM (2.12 times its volume share), the kidneys for CKD (1.89) and the spine and aortic region for CVD, IHD, HTN and
CKD (Fig.~\ref{fig:saliency}). The released model showed similar patterns except for IHD, where more of its
evidence lay outside the body than for ours (1.16 against 0.62). For OST, both models drew evidence from outside the
body rather than from the spine.

%% file: generated/tab_comparison.tex
\begin{table*}[!t]
\caption{Test AUROC per disease and averaged over the six diseases. Published rows are taken from the Merlin paper; all other rows were scored by us on the same 1,243 test scans with the same labels. Bold: models selected on validation data (not the best test scores).}
\label{tab:comparison}
\centering
\scriptsize
\setlength{\tabcolsep}{2.5pt}
\begin{tabular}{@{}l r *{6}{c} c c c@{}}
\toprule
Model & Train & CVD & IHD & HTN & DM & CKD & OST & Mean [95\% CI] & $\Delta$ vs released & Better\textsuperscript{c} \\
\midrule
\multicolumn{11}{@{}l}{\emph{Published (Merlin paper; fine-tuned end to end on the image)}} \\
ResNet152, ImageNet (I3D) init. & 404--527 & 0.68 & 0.68 & 0.71 & 0.74 & 0.74 & 0.74 & 0.71 [0.70, 0.73] & & \\
\quad + EHR pretraining & 404--527 & 0.73 & 0.74 & 0.74 & 0.72 & 0.76 & 0.68 & 0.73 [0.71, 0.74] & & \\
\quad + EHR + report pretraining (Merlin) & 404--527 & 0.74 & 0.76 & 0.75 & 0.72 & 0.77 & 0.80 & 0.757 [0.743, 0.772] & & \\
\multicolumn{11}{@{}l}{\emph{Other published work, same test set}} \\
GreenRFM, fine-tuned (preprint) & 656 & \multicolumn{6}{c}{n.r.} & 0.759 [0.736, 0.780] & & \\
\multicolumn{11}{@{}l}{\emph{Evaluated in this study on the same 1,243 test scans}} \\
Released checkpoint (run by us) & n.d. & 0.798 & 0.791 & 0.795 & 0.795 & 0.835 & 0.835 & 0.808 [0.786, 0.829] & reference &  \\
Ours: image only (LR) & 656 & 0.784 & 0.793 & 0.751 & 0.807 & 0.791 & 0.852 & 0.796 [0.777, 0.816] & $-$0.012 [$-$0.028, +0.004] & 0 \\
\textbf{Ours: selected, ensemble of LRs\textsuperscript{a}} & 656 & 0.784 & 0.815 & 0.773 & 0.812 & 0.838 & 0.852 & \textbf{0.812} [0.793, 0.831] & +0.004 [$-$0.011, +0.020] & 0 \\
Ours: image only (LR) & 10,519 & 0.797 & 0.830 & 0.786 & 0.785 & 0.835 & 0.859 & 0.815 [0.797, 0.835] & +0.007 [$-$0.007, +0.020] & 1 \\
Ours: image + report + age/sex (LR) & 10,519 & 0.811 & 0.857 & 0.807 & 0.816 & 0.851 & 0.861 & 0.834 [0.816, 0.851] & +0.026 [+0.011, +0.040] & 1 \\
\textbf{Ours: selected, transformer\textsuperscript{b}} & 10,519 & 0.802 & 0.860 & 0.807 & 0.849 & 0.866 & 0.865 & \textbf{0.841} [0.822, 0.860] & +0.033 [+0.020, +0.048] & 3 \\
\bottomrule
\end{tabular}
\par\vspace{2pt}\parbox{\textwidth}{\scriptsize Published per-disease values: arXiv v2 Table~10 (two decimals); published mean: Nature version~\cite{blankemeier2026merlin}. Train: number of training scans (paper: 404--527 per disease; n.d., not documented for the released checkpoint). \textsuperscript{a}Mean of three logistic regressions on the image, the report and age/sex. \textsuperscript{b}Modality-token transformer on image, report, regex findings, organ volumes and age/sex. \textsuperscript{c}Diseases significantly better than the released model (DeLong, Holm-corrected). $\Delta$: paired bootstrap of the mean AUROC difference (1,000 resamples).}
\end{table*}

%% file: generated/tab_metrics.tex
\begin{table*}[!t]
\caption{All test metrics for the released Merlin checkpoint and the two validation-selected models. $\Delta$: ours minus released, paired bootstrap over test scans (1,000 resamples). Thresholds were chosen on the validation set.}
\label{tab:metrics}
\centering
\scriptsize
\setlength{\tabcolsep}{3pt}
\begin{tabular}{@{}l c c c c c@{}}
\toprule
Metric (mean over six diseases) & Released & Ours, 656 & $\Delta$ [95\% CI] & Ours, 10,519 & $\Delta$ [95\% CI] \\
\midrule
\multicolumn{6}{@{}l}{\emph{Discrimination}} \\
AUROC & 0.808 & 0.812 & +0.004 [$-$0.011, +0.020] & 0.841 & +0.033 [+0.020, +0.048] \\
Partial AUROC (FPR $\leq$ 0.2) & 0.692 & 0.683 & $-$0.009 [$-$0.029, +0.009] & 0.739 & +0.047 [+0.027, +0.069] \\
AUPRC & 0.548 & 0.521 & $-$0.027 [$-$0.059, +0.005] & 0.636 & +0.087 [+0.054, +0.121] \\
\multicolumn{6}{@{}l}{\emph{Overall and calibration}} \\
Brier score ($\downarrow$) & 0.130 & 0.134 & +0.003 [+0.000, +0.007] & 0.111 & $-$0.020 [$-$0.025, $-$0.015] \\
Log-loss ($\downarrow$) & 0.418 & 0.423 & +0.005 [$-$0.003, +0.013] & 0.356 & $-$0.062 [$-$0.075, $-$0.048] \\
ECE ($\downarrow$)\textsuperscript{a} & 0.085 & 0.077 & $-$0.008 & 0.031 & $-$0.054 \\
Calibration slope (ideal 1)\textsuperscript{b} & 1.85 [1.66, 2.07] & 2.62 [2.39, 2.88] & +0.77 [+0.56, +0.97] & 0.93 [0.86, 1.03] & $-$0.74 [$-$0.97, $-$0.52] \\
\multicolumn{6}{@{}l}{\emph{At the validation-chosen threshold}} \\
Sensitivity & 0.786 & 0.751 & $-$0.035 [$-$0.069, $-$0.002] & 0.754 & $-$0.032 [$-$0.063, +0.000] \\
Specificity & 0.653 & 0.711 & +0.058 [+0.037, +0.078] & 0.763 & +0.110 [+0.088, +0.130] \\
PPV & 0.367 & 0.396 & +0.029 [+0.012, +0.046] & 0.440 & +0.073 [+0.054, +0.092] \\
NPV & 0.919 & 0.917 & $-$0.002 [$-$0.012, +0.008] & 0.920 & +0.001 [$-$0.008, +0.010] \\
Balanced accuracy & 0.720 & 0.731 & +0.011 [$-$0.008, +0.031] & 0.758 & +0.039 [+0.022, +0.057] \\
MCC & 0.351 & 0.378 & +0.027 [$-$0.003, +0.057] & 0.429 & +0.078 [+0.051, +0.108] \\
Sensitivity at 90\% specificity & 0.504 & 0.486 & $-$0.019 [$-$0.058, +0.017] & 0.565 & +0.061 [+0.021, +0.100] \\
Specificity at 90\% sensitivity & 0.572 & 0.494 & $-$0.079 [$-$0.100, $-$0.057] & 0.537 & $-$0.036 [$-$0.059, $-$0.013] \\
\multicolumn{6}{@{}l}{\emph{Clinical utility}} \\
Net benefit, 10\% threshold & 0.126 & 0.128 & +0.002 [$-$0.001, +0.005] & 0.142 & +0.016 [+0.011, +0.021] \\
Net benefit, 20\% threshold & 0.083 & 0.089 & +0.006 [$-$0.001, +0.014] & 0.106 & +0.023 [+0.016, +0.030] \\
Net benefit, 30\% threshold & 0.060 & 0.052 & $-$0.008 [$-$0.017, +0.001] & 0.081 & +0.021 [+0.013, +0.030] \\
\bottomrule
\end{tabular}
\par\vspace{2pt}\parbox{\textwidth}{\scriptsize \textsuperscript{a}Expected calibration error (10 equal-width bins); point estimates only, because its bootstrap distribution is biased upwards. \textsuperscript{b}Value [95\% CI] per model; $\Delta$ is the difference in distance from the ideal slope, $|$slope$-$1$|$ (negative = closer to 1). PPV/NPV: positive/negative predictive value; MCC: Matthews correlation coefficient.}
\end{table*}

%% file: generated/tab_inputs.tex
\begin{table}[!htb]
\caption{Value of each input for logistic regression: test mean AUROC over six diseases and the paired difference from the image-only model [95\% bootstrap CI].}
\label{tab:inputs}
\centering
\scriptsize
\setlength{\tabcolsep}{3pt}
\begin{tabular}{@{}l c c@{}}
\toprule
Inputs & AUROC & $\Delta$ vs image [95\% CI] \\
\midrule
\multicolumn{3}{@{}l}{\emph{656 training scans}} \\
Image (reference) & 0.796 & reference \\
Report only & 0.780 & $-$0.017 [$-$0.035, $-$0.000] \\
Image + age/sex & 0.796 & +0.000 [$-$0.000, +0.000] \\
Image + report + age/sex & 0.811 & +0.014 [+0.009, +0.019] \\
\quad + regex findings & 0.811 & +0.014 [+0.010, +0.020] \\
\quad + LLM findings & 0.811 & +0.015 [+0.010, +0.020] \\
\quad + organ volumes & 0.809 & +0.013 [+0.006, +0.019] \\
\quad + acquisition\textsuperscript{a} & 0.811 & +0.014 [+0.009, +0.019] \\
\multicolumn{3}{@{}l}{\emph{10,519 training scans}} \\
Image (reference) & 0.815 & reference \\
Report only & 0.813 & $-$0.003 [$-$0.019, +0.014] \\
Image + age/sex & 0.816 & +0.001 [$-$0.000, +0.002] \\
Image + report + age/sex & 0.834 & +0.018 [+0.011, +0.026] \\
\quad + regex findings & 0.835 & +0.019 [+0.011, +0.027] \\
\quad + organ volumes & 0.833 & +0.017 [+0.009, +0.026] \\
\quad + acquisition\textsuperscript{a} & 0.834 & +0.019 [+0.011, +0.026] \\
\bottomrule
\end{tabular}
\par\vspace{2pt}\parbox{\columnwidth}{\scriptsize Indented rows add one input to image + report + age/sex. LLM findings exist for the five-year cohort only. \textsuperscript{a}Sensitivity analysis only (scanner settings may act as a proxy for the hospital workflow).}
\end{table}

%% file: sections/05_discussion.tex
\section{Discussion}
\label{sec:discussion}

\input{sections/table_literature}

\subsection{Why the Report Helps}
\label{s:05-why-the-report-helps}
The simplest explanation, that the report names the future diagnosis, does not fit the data. Target diagnoses
appear in only 38 of 2,488 cohort reports, and masking them changed nothing. The 31 LLM findings carried much less
signal than the report embedding and added nothing to it, so the report's value seems to lie in the description
as a whole rather than in a few predefined findings. Individual findings were associated with onset in clinically
plausible ways, and the image evidence fell on plausible organs (liver for diabetes, kidneys for CKD). The
impression mattered to the single LR but not to the more flexible models, which may recover the same information
from the findings section.

\subsection{Frozen Features, More Labels and Fine-Tuning}
\label{s:05-frozen-features-more-labels-and-fine-tun}
An LR on the frozen image embedding came within 0.012 AUROC of the fine-tuned model. With all labelled scans the
frozen route overtook it, using models that train in minutes on a laptop. This agrees with the observation that
good pretrained features can make full fine-tuning unnecessary~\cite{kumar2022finetuning}, as GreenRFM's small gap
between linear probing and fine-tuning also suggests~\cite{li2026greenrfm}. The added scans had been seen by the
Merlin encoders during pretraining. The larger training set is therefore not an independent sample, although the
test scans never were.

\subsection{The 0.757 Versus 0.808 Discrepancy}
\label{s:05-the-0-757-versus-0-808-discrepancy}
The checks in Section~\ref{sec:res_comparison} and the differing training counts point to a difference in
evaluation rule or labels behind the 0.051 gap. Published numbers can mislead when protocol details are not
public~\cite{varoquaux2022failures}, and re-scoring a released model on the same scans is a cheap safeguard against
this. We have asked the authors about the gap, and our claims rest on the paired comparison with the released
checkpoint.

\subsection{Comparison With Other Studies and Clinical Use}
\label{s:05-comparison-with-other-studies}
Only the first block of Table~\ref{tab:literature} shares our patients, labels and test set. The other studies
differ in cohort, outcome, horizon and prevalence, so their numbers give context rather than a ranking. Five of the
eleven whose methods we could read were validated externally, which our study has not yet been. In practice, a
model like ours could run in the background on archived scans and signed reports and flag patients whose five-year
risk warrants preventive follow-up, a use for which calibration matters as much as ranking.

\subsection{Limitations}
\label{s:05-limitations}
The study is retrospective and comes from one health system, and the vendor-shift experiment is only a partial
substitute for external validation. Our larger training set was drawn from Merlin's pretraining data. The
0.757--0.808 discrepancy remains unresolved, and the released labels differ from those of the paper. Outcomes are
correlated and derived from diagnosis codes, which can lag behind or miss disease. Bootstrap intervals resample
scans, not patients. The Black subgroup was too small to assess, and the class activation maps are coarse. In the
released model, the IHD evidence outside the body may indicate a non-anatomical
shortcut~\cite{geirhos2020shortcut,degrave2021covid}, a hypothesis that needs dedicated testing. Many models were
compared, and only the two pre-specified comparisons are confirmatory.

%% file: sections/table_literature.tex
\begin{table*}[!t]
\centering
\scriptsize
\caption{Five-year (or long-horizon) disease prediction from routine imaging. Only the rows in panel~(a) use the same
patients, labels and test set as this study and can be compared directly. Panel~(b) lists other opportunistic-imaging
studies for context. Their cohorts, outcome definitions, horizons and prevalence differ, so their numbers must not be
ranked against panel~(a). AUROC as reported by each study (95\% CI where given). n.r.: not reported in the source read.}
\label{tab:literature}
\setlength{\tabcolsep}{3pt}
\begin{tabular}{@{}>{\raggedright\arraybackslash}p{2.4cm}>{\raggedright\arraybackslash}p{1.9cm}>{\raggedright\arraybackslash}p{2.7cm}>{\raggedright\arraybackslash}p{2.6cm}>{\raggedright\arraybackslash}p{2.1cm}>{\raggedright\arraybackslash}p{1.4cm}>{\raggedright\arraybackslash}p{2.7cm}@{}}
\toprule
Study & Imaging & Inputs & Outcome (horizon) & Cohort & Validation & AUROC as reported \\
\midrule
\multicolumn{7}{@{}l}{\emph{(a) Same Merlin five-year task and test set (1,243 scans)}} \\

Merlin, published~\cite{blankemeier2026merlin} & Abdominal CT & Image (encoder pretrained with reports, EHR codes) & 6 chronic diseases, incident (5\,y) & 656 train / 1,243 test & Internal & 0.757 [0.743, 0.772] (mean) \\

Merlin, released checkpoint (this study) & Abdominal CT & Image & As above & 1,243 test & Internal & 0.808 [0.786, 0.829] (mean) \\

GreenRFM~\cite{li2026greenrfm} (preprint) & Abdominal CT & Image & As above & 656 train / 1,243 test & Internal & 0.759 [0.736, 0.780] fine-tuned; 0.753 [0.731, 0.775] linear probe \\

This study, 656 training scans & Abdominal CT & Image + report + age/sex (frozen) & As above & 656 train / 1,243 test & Internal & 0.812 [0.793, 0.831] (mean) \\
This study, all labelled scans & Abdominal CT & Image + report + findings + organ volumes + age/sex (frozen) & As above & 10,519 train / 1,243 test & Internal & 0.841 [0.822, 0.860] (mean) \\
\midrule
\multicolumn{7}{@{}l}{\emph{(b) Other opportunistic-imaging studies (not comparable)}} \\

Zambrano Chaves et al.~\cite{zambrano2023ihd} & Abdominopelvic CT (L3 slice) & Image + body composition + EMR & IHD, incident (1\,y, 5\,y) & 8,139 examinations & Internal & 5\,y: 0.81 (0.75--0.86); image only 0.78 \\

Pickhardt et al.~\cite{pickhardt2020lancet} & Abdominal CT (screening) & Automated CT biomarkers & Death; MI, stroke, heart failure (2\,y, 5\,y) & 9,223 adults & Internal & Death, 5\,y: 0.743 (one biomarker); 2\,y: 0.811 (combined) \\

Liu et al.~\cite{liu2024hip} & Abdominal CT & Bone, muscle, fat biomarkers & Hip fracture (10\,y) & 6,926 (case--control) & Internal & 0.733 \\

Tallam et al.~\cite{tallam2022dm} & Abdominal CT (non-contrast) & CT biomarkers + clinical & Type 2 diabetes, before/after CT & 8,992 (test) & Test set & 0.81 / 0.85 \\

Pyrros et al.~\cite{pyrros2023dm} & Chest radiograph & Image + EHR & Type 2 diabetes (detection) & 9,943 (prospective test) & External & 0.84 internal; 0.77 external \\

Lu et al.~\cite{lu2019mortality} & Chest radiograph & Image & All-cause mortality (12\,y; 6\,y) & 10,464 test; 5,493 external & External & 0.75 (12\,y); 0.68 (6\,y, external) \\

Mikhael et al.~\cite{mikhael2023sybil} & Low-dose chest CT & Image & Lung cancer (1--6\,y) & 6,282 / 8,821 / 12,280 (validation) & External & 1\,y: 0.92 / 0.86 / 0.94 \\

Zhou et al.~\cite{zhou2023retfound} & Retinal photographs & Image (foundation model) & MI, heart failure, stroke, incident (3\,y) & MEH-AlzEye subsets & External (UK Biobank) & MI 0.737; heart failure 0.794; stroke 0.754 (internal) \\
\bottomrule
\end{tabular}
\end{table*}

%% file: sections/06_conclusion.tex
\section{Conclusion}
\label{s:06-conclusion}
The radiology report, already written for almost every abdominal CT, adds prognostic information to a strong 3D CT
foundation model, and it does more than restate the diagnosis. Light models on frozen Merlin features, combined
with the report and trained on all available labels, predicted five-year onset of six chronic diseases better than
the fine-tuned released model on the same scans. They were also better calibrated and gave higher net benefit. With
the original 656 training scans the two performed alike. External validation comes next, followed by a model that
uses the report only during training, in the spirit of learning with privileged information~\cite{vapnik2009lupi},
so that image-only prediction can benefit as well.

%% file: sections/07_declarations.tex
\section*{Declaration of Generative AI Use}
\label{s:07-ai-declaration}
During the preparation of this work, the authors used Claude (Anthropic) to assist with writing and editing the
text and preparing the figures. After using this tool, the authors reviewed, verified and edited all content as
needed and take full responsibility for the content of the publication.

\section*{Data and Code Availability}
\label{s:07-data-and-code-availability}
The Merlin dataset and model weights are publicly available from the Stanford AIMI Center under its data use
agreement~\cite{blankemeier2026merlin}. Patient identifiers were taken from Merlin Plus~\cite{bassi2026merlinplus}.
Aggregate results are available from the authors, and the analysis code will be released publicly upon
publication.

%% file: sections/08_supplement.tex
\ifdefined\suppstandalone\else\clearpage\fi
\begingroup
\setcounter{table}{0}
\setcounter{figure}{0}
\renewcommand{\thetable}{S\arabic{table}}
\renewcommand{\thefigure}{S\arabic{figure}}
\renewcommand{\theHtable}{S\arabic{table}}
\renewcommand{\theHfigure}{S\arabic{figure}}
\makeatletter
\let\supp@table\table \let\endsupp@table\endtable
\let\supp@figure\figure \let\endsupp@figure\endfigure
\renewenvironment{table}[1][]{\supp@table[H]}{\endsupp@table}
\renewenvironment{table*}[1][]{\supp@table[H]}{\endtable}%
\renewenvironment{figure}[1][]{\supp@figure[H]}{\endsupp@figure}
\makeatother

\section*{Supplementary Material}
\label{sec:supplement}
\noindent All results refer to the 1,243 test scans unless stated otherwise, and abbreviations follow the main
text. ``Released'' denotes the released Merlin five-year checkpoint, which we ran on the same scans. Our models were
trained on the 656 five-year training scans or on all 10,519 labelled scans.

\subsection*{S1. Data and Inputs}
Table~\ref{tab:input_defs} describes the model inputs. The flow of scans from the release to our splits is shown
in Fig.~\ref{fig:s_flow}, and Fig.~\ref{fig:labels} gives the label codes per disease and split. Full cohort
characteristics are in Table~\ref{tab:s_cohort}. Table~\ref{tab:s_schema} lists the findings that the local
language model extracted.

\input{sections/table_inputs_described}

\begin{figure}[!htbp]
\centering
\includegraphics[width=0.92\textwidth]{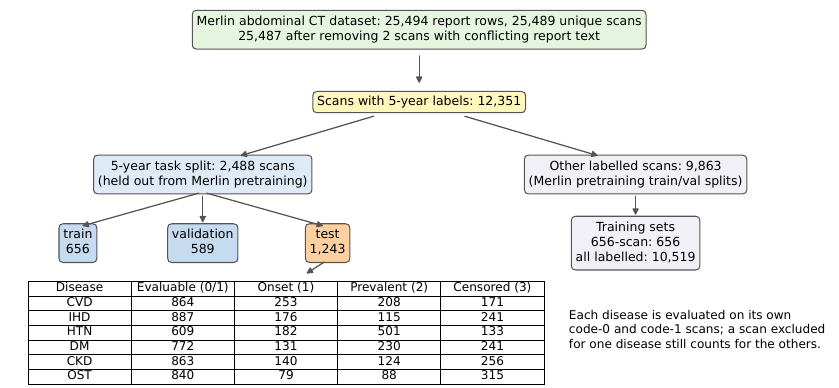}
\caption{Flow of scans from the released dataset to the five-year splits and the two training sets, with the
number of test scans per disease that are evaluable (code 0 or 1), developed the disease (code 1), had it before
the scan (code 2) or were censored (code 3).}
\label{fig:s_flow}
\end{figure}

\begin{figure}[!htbp]
\centering
\includegraphics[width=\textwidth]{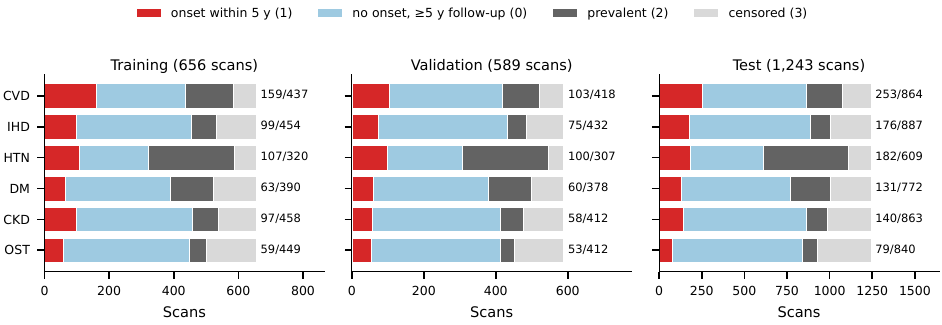}
\caption{Five-year label codes per disease in the training, validation and test splits. Code 1 is onset within
five years and code 0 no onset with at least five years of follow-up. Code 2 marks a diagnosis before the scan
(prevalent) and code 3 a censored scan (shorter follow-up without diagnosis). Codes 2 and 3 are excluded for that
disease only. The numbers give cases / evaluable scans.}
\label{fig:labels}
\end{figure}

\input{generated/stab_cohort_full}
\input{generated/stab_schema}

\FloatBarrier
\Needspace{12\baselineskip}
\subsection*{S2. Comparison With the Released Checkpoint}
In Table~\ref{tab:s_diag} the released checkpoint's score is recomputed under alternative output orders and label
rules. Table~\ref{tab:s_perdisease} gives the per-disease differences of our models from it.

\input{generated/stab_diagnostics}
\input{generated/stab_perdisease}

\FloatBarrier
\Needspace{0.5\textheight}
\subsection*{S3. All Metrics and ROC Curves}
Fig.~\ref{fig:allmetrics} shows all eighteen metrics for the released checkpoint and four of our models, the
image-only ones included. The ROC curves per disease are in Fig.~\ref{fig:roc}.

\begin{figure}[!htbp]
\centering
\includegraphics[width=\textwidth]{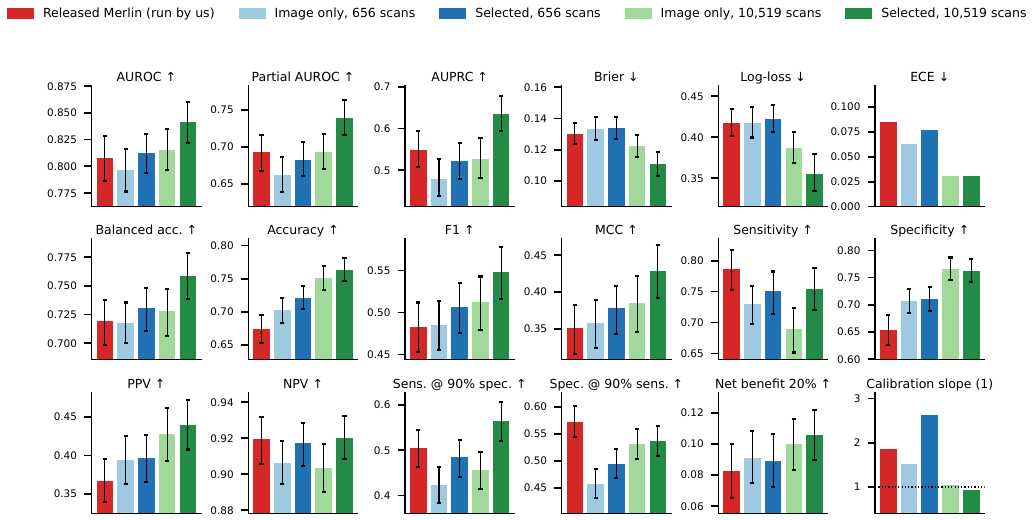}
\caption{Eighteen test metrics, each averaged over the six diseases, for the released checkpoint and our image-only
and selected models trained on 656 or 10,519 scans. Error bars show 95\% bootstrap CIs. ECE and calibration slope
are point estimates here, and Table~\ref{tab:metrics} gives the slope's CI. Arrows point in the direction of better
values, and the calibration slope is ideal at 1 (dotted line). Threshold metrics use the threshold chosen on
validation, and net benefit is shown at a 20\% risk threshold.}
\label{fig:allmetrics}
\end{figure}

\begin{figure}[!htbp]
\centering
\includegraphics[width=0.82\textwidth]{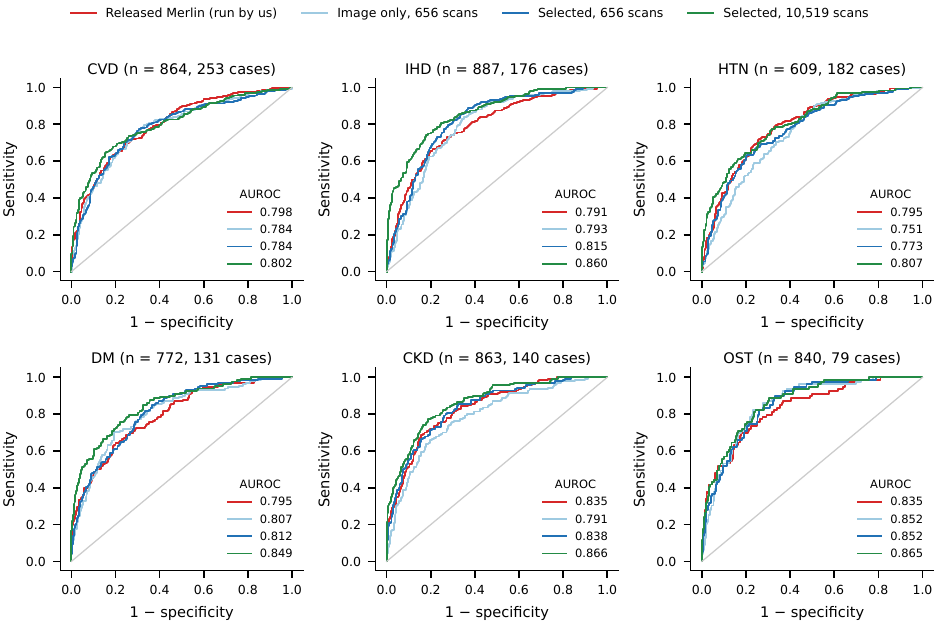}
\caption{ROC curves per disease on the test set, with the number of evaluable scans and cases and each model's
AUROC. The diagonal is chance.}
\label{fig:roc}
\end{figure}

\FloatBarrier
\Needspace{12\baselineskip}
\subsection*{S4. The Report: Leakage Checks and Associated Findings}
For Table~\ref{tab:s_leakage}, the 656-scan models were run again with the target diagnoses masked or the
impression removed. Table~\ref{tab:s_assoc} lists the report findings most significantly associated with
five-year onset.

\input{generated/stab_leakage}
\input{generated/stab_assoc}

\FloatBarrier
\Needspace{0.5\textheight}
\subsection*{S5. Training Dynamics and Model Settings}
Learning curves of the neural fusion models are shown in Fig.~\ref{fig:learning}. Table~\ref{tab:s_overfit}
reports how early stopping affected the test AUROC, and the settings of all models are in
Table~\ref{tab:s_hyper}.

\begin{figure}[!htbp]
\centering
\includegraphics[width=0.8\textwidth]{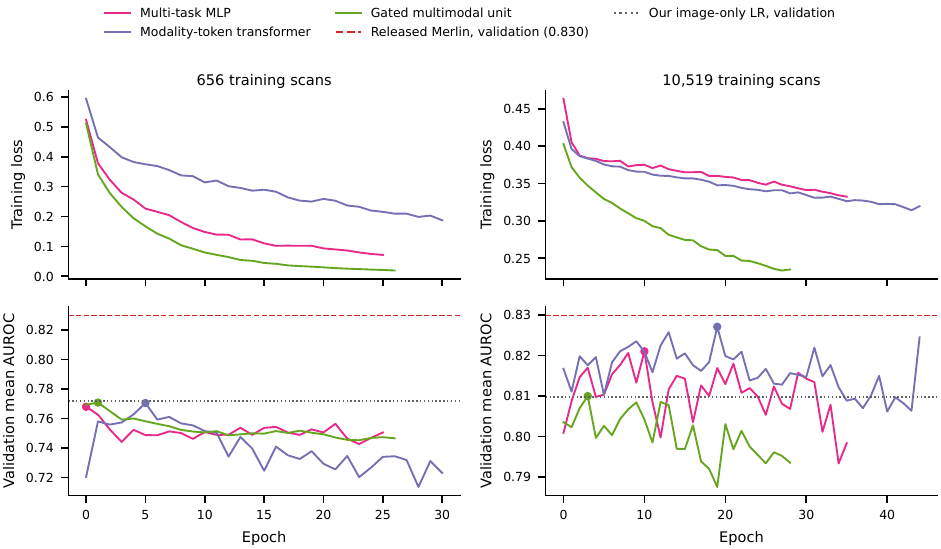}
\caption{Learning curves of the neural fusion models on image + report + age/sex (selected configuration, one seed).
The top row shows the training loss and the bottom row the validation mean AUROC after each epoch, where epoch 0
is the first pass over the training data. Dots mark the epoch kept by early stopping. The dashed line is released
Merlin on validation, the dotted line our image-only LR on validation.}
\label{fig:learning}
\end{figure}

\input{generated/stab_overfit}
\input{generated/stab_hyper}

\FloatBarrier
\Needspace{12\baselineskip}
\subsection*{S6. Robustness and Fairness}
Table~\ref{tab:s_subgroups} compares the released checkpoint with our model trained on 10,519 scans within
subgroups. For Table~\ref{tab:s_sens} we repeated the evaluation after removing groups of test scans. The cost of a
scanner vendor that was unseen in training is given in Table~\ref{tab:s_vendor}.

\input{generated/stab_subgroups}
\input{generated/stab_sensitivity}
\input{generated/stab_vendor}

\FloatBarrier
\endgroup

%% file: sections/table_inputs_described.tex
\begin{table}[!htbp]
\caption{Inputs given to the models. Letters are the abbreviations used in the input combinations (for example,
I+R+D = image + report + age/sex; ALL = I+R+Z+S+D).}
\label{tab:input_defs}
\centering
\footnotesize
\setlength{\tabcolsep}{4pt}
\begin{tabular}{@{}l>{\raggedright\arraybackslash}p{12.6cm}@{}}
\toprule
Input & Description \\
\midrule
Image (I) & Pooled output of Merlin's frozen image encoder, 2,048 values per scan; the released precomputed embeddings
matched our own run of the encoder on 1,832 scans. \\
Report (R) & Merlin's frozen text encoder (Clinical-Longformer) applied to the full report; 512 values in the shared
image--text space. \\
LLM findings (L) & 31 imaging findings extracted from each report by Qwen3-14B run locally, each coded as present or
uncertain with a severity; the six target diagnoses are not in the schema (Table~\ref{tab:s_schema}). Five-year
cohort only. \\
Regex findings (Z) & The dataset's 30 report-derived finding labels, distributed with the Merlin
release. \\
Organ volumes (S) & Volumes of 117 structures from the released TotalSegmentator masks, with two quality features
(number of structures present, total volume) and a flag for scans without a segmentation. \\
Age and sex (D) & Age in years and sex; the 8 cohort scans with missing values received the training-median age and
an ``unknown'' sex category. \\
Acquisition (A) & Contrast, peak kilovoltage, tube current (log), slice thickness, vendor and contrast phase.
Sensitivity analysis only, because these settings may encode the hospital workflow rather than the
patient. \\
Race & Never a predictor; used only to define subgroups. \\
\bottomrule
\end{tabular}
\end{table}

%% file: generated/stab_cohort_full.tex
\begin{table*}[!htbp]
\caption{Full cohort characteristics. Five-year subset: the 2,488 scans of the released five-year split; all labelled: the 10,519-scan training set. SMD: standardised difference between the five-year subset and the rest of the dataset. Evaluable: code 0 or 1 for that disease.}
\label{tab:s_cohort}
\centering
\scriptsize
\setlength{\tabcolsep}{4pt}
\begin{tabular}{@{}l rrrr@{}}
\toprule
Characteristic & Full dataset & Five-year subset & All labelled & SMD \\
\midrule
Scans, n & 25,487 & 2,488 & 10,519 &  \\
Patients, n (Merlin Plus identifiers) & 18,092 (335 scans without ID) & 1,736 (45 scans without ID) & 7,369 (161 scans without ID) &  \\
Age, mean (SD) & 54.2 (19.0) & 54.6 (18.5) & 54.4 (18.3) & 0.03 \\
Age, median [IQR] & 55 [40--68] & 56 [41--68] & 55 [41--68] &  \\
Age $<$ 18 y & 364 (1.4\%) & 32 (1.3\%) & 137 (1.3\%) &  \\
Age missing & 77 & 8 & 34 &  \\
Sex: Female & 14,299 (56.1\%) & 1,475 (59.3\%) & 6,066 (57.7\%) & 0.07 \\
Sex: Male & 11,109 (43.6\%) & 1,005 (40.4\%) & 4,419 (42.0\%) & $-$0.07 \\
Sex: unknown/missing & 79 (0.3\%) & 8 (0.3\%) & 34 (0.3\%) &  \\
Race: White & 12,536 (49.2\%) & 1,267 (50.9\%) & 5,358 (50.9\%) & 0.04 \\
Race: Asian & 3,681 (14.4\%) & 316 (12.7\%) & 1,491 (14.2\%) & $-$0.06 \\
Race: Black & 1,452 (5.7\%) & 148 (5.9\%) & 652 (6.2\%) & 0.01 \\
Race: Other & 6,980 (27.4\%) & 678 (27.3\%) & 2,701 (25.7\%) & $-$0.0 \\
Race: Pacific Isl./Native Am. & 496 (1.9\%) & 52 (2.1\%) & 206 (2.0\%) & 0.01 \\
Race: Unknown/missing & 342 (1.3\%) & 27 (1.1\%) & 111 (1.1\%) & $-$0.03 \\
Contrast-enhanced & 23,874 (93.7\%) & 2,373 (95.4\%) & 9,994 (95.0\%) & 0.08 \\
Phase: portal venous & 25,095 (98.5\%) & 2,451 (98.5\%) & 10,364 (98.5\%) &  \\
Phase: other / missing & 392 (1.5\%) & 37 (1.5\%) & 155 (1.5\%) &  \\
Scanner: GE & 15,497 (60.8\%) & 1,532 (61.6\%) & 6,488 (61.7\%) & 0.02 \\
Scanner: Siemens & 9,905 (38.9\%) & 947 (38.1\%) & 3,995 (38.0\%) & $-$0.02 \\
Scanner: other / missing & 85 (0.3\%) & 9 (0.4\%) & 36 (0.3\%) &  \\
CVD: developed / evaluable & 2,543/8,334 (30.5\%) & 515/1,719 (30.0\%) & 2,187/7,052 (31.0\%) &  \\
IHD: developed / evaluable & 1,985/8,792 (22.6\%) & 350/1,773 (19.7\%) & 1,734/7,473 (23.2\%) &  \\
HTN: developed / evaluable & 1,990/6,136 (32.4\%) & 389/1,236 (31.5\%) & 1,708/5,220 (32.7\%) &  \\
DM: developed / evaluable & 1,198/7,644 (15.7\%) & 254/1,540 (16.5\%) & 1,007/6,494 (15.5\%) &  \\
CKD: developed / evaluable & 1,524/8,758 (17.4\%) & 295/1,733 (17.0\%) & 1,326/7,483 (17.7\%) &  \\
OST: developed / evaluable & 918/8,444 (10.9\%) & 191/1,701 (11.2\%) & 786/7,192 (10.9\%) &  \\
CVD: already diagnosed (2) / censored (3) & 2,551 / 1,466 & 458 / 311 & 2,239 / 1,228 &  \\
IHD: already diagnosed (2) / censored (3) & 1,431 / 2,128 & 246 / 469 & 1,263 / 1,783 &  \\
HTN: already diagnosed (2) / censored (3) & 5,062 / 1,153 & 1,007 / 245 & 4,323 / 976 &  \\
DM: already diagnosed (2) / censored (3) & 2,356 / 2,351 & 482 / 466 & 2,006 / 2,019 &  \\
CKD: already diagnosed (2) / censored (3) & 1,164 / 2,429 & 267 / 488 & 976 / 2,060 &  \\
OST: already diagnosed (2) / censored (3) & 924 / 2,983 & 179 / 608 & 796 / 2,531 &  \\
\bottomrule
\end{tabular}
\end{table*}

%% file: generated/stab_schema.tex
\begin{table}[!htbp]
\caption{The 31 imaging findings extracted from each report by the local LLM (status: present or uncertain; severity: mild, moderate, severe or unspecified). The six target diagnoses are not in the schema.}
\label{tab:s_schema}
\centering
\scriptsize
\setlength{\tabcolsep}{3pt}
\begin{tabular}{@{}l p{0.66\columnwidth}@{}}
\toprule
Group & Findings \\
\midrule
vascular & aortic calcification or atherosclerosis, coronary artery calcification, other arterial calcification, aortic aneurysm or ectasia \\
heart and lung bases & cardiomegaly, pericardial effusion, pleural effusion \\
liver & hepatic steatosis, cirrhotic morphology, hepatomegaly \\
pancreas & pancreatic atrophy, pancreatic fatty infiltration, pancreatic calcification \\
kidneys & renal atrophy or cortical thinning, renal cysts, renal scarring, renal stones, hydronephrosis \\
adrenals & adrenal nodule or thickening \\
spleen and gallbladder & splenomegaly, gallstones \\
bones & osteopenia or low bone density, vertebral compression fracture, other fracture, degenerative spine changes \\
body composition & increased visceral or subcutaneous fat, muscle wasting or sarcopenia, anasarca or body wall edema \\
other & ascites, prior bariatric surgery, hiatal hernia \\
\bottomrule
\end{tabular}
\end{table}

%% file: generated/stab_diagnostics.tex
\begin{table}[!htbp]
\caption{Diagnostics for the difference between the published (0.757) and the re-scored (0.808) mean test AUROC: alternative assignments of the six model outputs to the diseases (all 720 orders), and alternative label rules.}
\label{tab:s_diag}
\centering
\scriptsize
\setlength{\tabcolsep}{3pt}
\begin{tabular}{@{}l l c@{}}
\toprule
Check & Model & Mean AUROC \\
\midrule
Output order: documented & Released & 0.808 \\
Output order: worst of 720 & Released & 0.775 \\
Output order: best of 720 & Released & 0.809 \\
Labels 1 vs 0 (paper) & Released & 0.808 \\
Labels 1 vs 0 (paper) & Our image LR (656) & 0.796 \\
Labels 1 vs 0+3 (censored negative) & Released & 0.740 \\
Labels 1 vs 0+3 (censored negative) & Our image LR (656) & 0.735 \\
Labels 1+2 vs 0 (prevalent positive) & Released & 0.808 \\
Labels 1+2 vs 0 (prevalent positive) & Our image LR (656) & 0.805 \\
Labels 1+2 vs 0+3 & Released & 0.737 \\
Labels 1+2 vs 0+3 & Our image LR (656) & 0.745 \\
\bottomrule
\end{tabular}
\par\vspace{2pt}\parbox{\columnwidth}{\scriptsize Codes: 0 no onset with $\geq$5 years of follow-up; 1 onset within 5 years; 2 prevalent; 3 censored.}
\end{table}

%% file: generated/stab_perdisease.tex
\begin{table}[!htbp]
\caption{Per-disease AUROC difference from the released checkpoint on the test set. $^{*}$Holm-corrected DeLong $p<0.05$.}
\label{tab:s_perdisease}
\centering
\scriptsize
\setlength{\tabcolsep}{2.5pt}
\begin{tabular}{@{}l cccccc@{}}
\toprule
Model & CVD & IHD & HTN & DM & CKD & OST \\
\midrule
Image LR (656) & $-$0.015 & +0.002 & $-$0.044$^{*}$ & +0.012 & $-$0.044$^{*}$ & +0.018 \\
Selected (656) & $-$0.014 & +0.024 & $-$0.021 & +0.017 & +0.003 & +0.017 \\
Image LR (10,519) & $-$0.001 & +0.039$^{*}$ & $-$0.008 & $-$0.010 & +0.000 & +0.024 \\
Selected (10,519) & +0.004 & +0.068$^{*}$ & +0.013 & +0.054$^{*}$ & +0.031$^{*}$ & +0.030 \\
\bottomrule
\end{tabular}
\end{table}

%% file: generated/stab_leakage.tex
\begin{table*}[!htbp]
\caption{Leakage checks (656 training scans; image + report + age/sex unless stated). Test mean AUROC with the full report, with every target-diagnosis term masked, additionally masking osteopenia, and with the impression section removed. Last column: gain over the image-only model when the impression is removed [95\% CI].}
\label{tab:s_leakage}
\centering
\scriptsize
\setlength{\tabcolsep}{3pt}
\begin{tabular}{@{}l c c c c c@{}}
\toprule
Model & Full & Masked & + osteopenia & No impression & Gain, no impression \\
\midrule
Ensemble of LRs (selected) & 0.8123 & 0.8122 & 0.8123 & 0.8105 & +0.014 [+0.005, +0.023] \\
Logistic regression & 0.8105 & 0.8105 & 0.8106 & 0.7990 & +0.003 [$-$0.004, +0.009] \\
Multi-task MLP & 0.8141 & 0.8145 & 0.8139 & 0.8129 & +0.017 [+0.008, +0.026] \\
Modality-token transformer & 0.8098 & 0.8098 & 0.8099 & 0.8088 & +0.013 [+0.001, +0.025] \\
Gated multimodal unit & 0.8220 & 0.8219 & 0.8219 & 0.8216 & +0.025 [+0.017, +0.035] \\
Report only, TF-IDF (LR) & 0.7470 & 0.7469 & -- & -- & -- \\
\bottomrule
\end{tabular}
\par\vspace{2pt}\parbox{\textwidth}{\scriptsize TF-IDF is insensitive to where a term occurs in the report and is therefore the stricter masking test.}
\end{table*}

%% file: generated/stab_assoc.tex
\begin{table}[!htbp]
\caption{Report findings (LLM-extracted) associated with five-year onset: odds ratios adjusted for age and sex, training and validation scans only, Benjamini--Hochberg FDR. 23 of 186 finding--disease pairs had $q<0.05$; the 12 with the smallest $q$ are shown.}
\label{tab:s_assoc}
\centering
\scriptsize
\setlength{\tabcolsep}{3pt}
\begin{tabular}{@{}l c c c@{}}
\toprule
Finding & Disease & OR [95\% CI] & $q$ \\
\midrule
splenomegaly & CVD & 3.9 [2.5, 6.0] & 0.000 \\
anasarca or body wall edema & CVD & 3.5 [2.0, 6.0] & 0.001 \\
cirrhotic morphology & OST & 5.6 [2.5, 12.6] & 0.002 \\
osteopenia or low bone density & OST & 3.7 [2.0, 6.9] & 0.002 \\
degenerative spine changes & CKD & 2.3 [1.5, 3.5] & 0.002 \\
splenomegaly & DM & 2.8 [1.7, 4.7] & 0.002 \\
hepatic steatosis & DM & 2.4 [1.5, 3.9] & 0.008 \\
other fracture & OST & 3.0 [1.6, 5.5] & 0.008 \\
other arterial calcification & CVD & 2.0 [1.4, 2.9] & 0.008 \\
cirrhotic morphology & CVD & 3.4 [1.7, 6.6] & 0.008 \\
hepatomegaly & DM & 3.4 [1.7, 6.7] & 0.009 \\
splenomegaly & HTN & 2.4 [1.5, 4.1] & 0.009 \\
\bottomrule
\end{tabular}
\end{table}

%% file: generated/stab_overfit.tex
\begin{table}[!htbp]
\caption{Overfitting check for the neural fusion models (656 training scans, image + report + age/sex; mean of 5 seeds). Test AUROC at the epoch kept by early stopping on validation, after 60 epochs, and at the best epoch in hindsight (test AUROC per epoch was recorded for this check only). Epochs are counted from 0 (0 = after the first pass over the training data).}
\label{tab:s_overfit}
\centering
\scriptsize
\setlength{\tabcolsep}{3pt}
\begin{tabular}{@{}l c c c c@{}}
\toprule
Model & Epoch kept & Kept & 60 epochs & Best epoch \\
\midrule
GMU & 0.6 & 0.813 & 0.796 & 0.817 \\
MLP & 1.2 & 0.800 & 0.778 & 0.801 \\
Transformer & 2.8 & 0.797 & 0.734 & 0.800 \\
\bottomrule
\end{tabular}
\end{table}

%% file: generated/stab_hyper.tex
\begin{table*}[!htbp]
\caption{Model settings. Every configuration was chosen on the validation split.}
\label{tab:s_hyper}
\centering
\scriptsize
\setlength{\tabcolsep}{3pt}
\begin{tabular}{@{}l p{0.72\textwidth}@{}}
\toprule
Model & Settings \\
\midrule
Logistic regression & L2 penalty; inverse strength $C \in$ \{0.0001, 0.0003, 0.001, 0.003, 0.01, 0.03, 0.1, 0.3, 1\} chosen per disease on validation AUROC; TF-IDF block weight \{1, 3, 10, 30\} (TF-IDF inputs only); deterministic \\
LightGBM & up to 3000 trees, learning rate 0.02, leaves \{7, 15\}, min.\ samples per leaf 20, subsample 0.8, column sample 0.5, L2 1.0; early stopping after 100 rounds on validation log-loss; 5 seeds \\
TabICL & package defaults (version 2.2.0); 3 seeds; runs with 10,519 training scans on a GPU (RTX A6000) \\
PCA (LightGBM, TabICL) & image 64, report 32, aligned image 32, organ volumes 32 components; fitted on training scans \\
Multi-task MLP & one hidden layer of 256 units, dropout 0.5; learning rate 0.001; weight decay \{0.0001, 0.001\} \\
Modality-token transformer & model width 64, 2 layers, 4 heads, dropout 0.2, modality dropout 0.15; learning rate 0.0005; weight decay \{0.001, 0.01\} \\
Gated multimodal unit & 128 hidden units per input, dropout 0.3; learning rate 0.001; weight decay \{0.0001, 0.001\} \\
Neural training & AdamW, batch size 64, at most 300 epochs, early stopping with patience 25 on validation mean AUROC; masked binary cross-entropy (codes 2 and 3 masked); 5 seeds, predictions averaged \\
Ensembles & mean of the image, report and age/sex LRs; stacked LR on their logits (5-fold cross-validated on validation); mean of all families trained on image + report + age/sex \\
\bottomrule
\end{tabular}
\end{table*}

%% file: generated/stab_subgroups.tex
\begin{table}[!htbp]
\caption{Subgroup performance on the test set: mean AUROC over the diseases with at least 10 cases and 10 non-cases in the subgroup ($k$), for the released checkpoint and our validation-selected model trained on 10,519 scans. $\Delta$: ours minus released [95\% bootstrap CI within the subgroup].}
\label{tab:s_subgroups}
\centering
\scriptsize
\setlength{\tabcolsep}{3pt}
\begin{tabular}{@{}l r c c c c@{}}
\toprule
Subgroup & $n$ & $k$ & Released & Ours & $\Delta$ [95\% CI] \\
\midrule
\multicolumn{6}{@{}l}{\emph{Sex}} \\
\quad Female & 714 & 6 & 0.798 & 0.830 & +0.032 [+0.014, +0.050] \\
\quad Male & 524 & 6 & 0.823 & 0.846 & +0.022 [$-$0.005, +0.049] \\
\multicolumn{6}{@{}l}{\emph{Age (years)}} \\
\quad $<$40 & 291 & 5 & 0.800 & 0.841 & +0.041 [+0.003, +0.087] \\
\quad 40--64 & 590 & 6 & 0.762 & 0.804 & +0.042 [+0.014, +0.066] \\
\quad $\geq$65 & 357 & 6 & 0.753 & 0.786 & +0.033 [$-$0.003, +0.072] \\
\multicolumn{6}{@{}l}{\emph{Race\textsuperscript{a}}} \\
\quad White & 629 & 6 & 0.831 & 0.846 & +0.016 [$-$0.004, +0.035] \\
\quad Asian & 184 & 5 & 0.783 & 0.863 & +0.080 [+0.038, +0.124] \\
\quad Black & 65 & 1 & 0.711 & 0.898 & +0.186 [$-$0.008, +0.402] \\
\quad Other & 332 & 6 & 0.785 & 0.821 & +0.036 [+0.010, +0.063] \\
\multicolumn{6}{@{}l}{\emph{Scanner vendor}} \\
\quad GE & 753 & 6 & 0.785 & 0.816 & +0.030 [+0.011, +0.050] \\
\quad Siemens & 485 & 6 & 0.831 & 0.872 & +0.040 [+0.019, +0.062] \\
\multicolumn{6}{@{}l}{\emph{Contrast}} \\
\quad Enhanced & 1,185 & 6 & 0.804 & 0.834 & +0.029 [+0.013, +0.044] \\
\quad Unenhanced & 53 & 4 & 0.829 & 0.927 & +0.098 [+0.020, +0.186] \\
\bottomrule
\end{tabular}
\par\vspace{2pt}\parbox{\columnwidth}{\scriptsize \textsuperscript{a}Race was used for evaluation only, never as a model input. The Black subgroup has one evaluable disease and is too small for conclusions.}
\end{table}

%% file: generated/stab_sensitivity.tex
\begin{table}[!htbp]
\caption{Sensitivity analyses: mean test AUROC after removing groups of scans from the test set.}
\label{tab:s_sens}
\centering
\scriptsize
\setlength{\tabcolsep}{3pt}
\begin{tabular}{@{}l r c c c@{}}
\toprule
Test set & $n$ & Released & Ours, 656 & Ours, 10,519 \\
\midrule
all test scans & 1,243 & 0.808 & 0.812 & 0.841 \\
without children ($<$ 18) & 1,227 & 0.804 & 0.809 & 0.838 \\
without missing age/sex & 1,238 & 0.809 & 0.813 & 0.841 \\
without non-contrast scans & 1,185 & 0.804 & 0.806 & 0.834 \\
\bottomrule
\end{tabular}
\par\vspace{2pt}\parbox{\columnwidth}{\scriptsize Retraining without children (logistic regression, image + report + age/sex): 656 training scans: 0.800 retrained vs 0.807 original (adult test scans); 10,519 training scans: 0.828 retrained vs 0.831 original (adult test scans).}
\end{table}

%% file: generated/stab_vendor.tex
\begin{table*}[!htbp]
\caption{Scanner-vendor shift. Each model was trained and selected only on the other vendor, or on a random mix of both vendors of the same size, and tested on the held-out vendor's test scans. Cost: AUROC lost by never seeing the test vendor [95\% CI].}
\label{tab:s_vendor}
\centering
\scriptsize
\setlength{\tabcolsep}{4pt}
\begin{tabular}{@{}l l l c c c@{}}
\toprule
Training scans & Test vendor & Model & Unseen & Mixed & Cost [95\% CI] \\
\midrule
656 & GE & LR, image & 0.750 & 0.769 & +0.019 [+0.002, +0.034] \\
656 & GE & LR, image + report + age/sex & 0.769 & 0.787 & +0.019 [+0.005, +0.033] \\
656 & GE & MLP, image + report + age/sex & 0.762 & 0.789 & +0.027 [+0.014, +0.041] \\
656 & GE & Transformer, image + report + age/sex & 0.767 & 0.787 & +0.020 [+0.003, +0.037] \\
656 & Siemens & LR, image & 0.784 & 0.822 & +0.037 [+0.023, +0.052] \\
656 & Siemens & LR, image + report + age/sex & 0.808 & 0.830 & +0.022 [+0.011, +0.033] \\
656 & Siemens & MLP, image + report + age/sex & 0.794 & 0.818 & +0.024 [+0.014, +0.034] \\
656 & Siemens & Transformer, image + report + age/sex & 0.817 & 0.823 & +0.006 [$-$0.013, +0.023] \\
10,519 & GE & LR, image & 0.778 & 0.795 & +0.017 [+0.007, +0.027] \\
10,519 & GE & LR, image + report + age/sex & 0.793 & 0.819 & +0.026 [+0.016, +0.036] \\
10,519 & GE & MLP, image + report + age/sex & 0.794 & 0.817 & +0.022 [+0.009, +0.035] \\
10,519 & GE & Transformer, image + report + age/sex & 0.798 & 0.808 & +0.010 [$-$0.002, +0.022] \\
10,519 & Siemens & LR, image & 0.845 & 0.846 & +0.001 [$-$0.009, +0.009] \\
10,519 & Siemens & LR, image + report + age/sex & 0.850 & 0.858 & +0.008 [$-$0.003, +0.018] \\
10,519 & Siemens & MLP, image + report + age/sex & 0.865 & 0.873 & +0.008 [$-$0.003, +0.018] \\
10,519 & Siemens & Transformer, image + report + age/sex & 0.864 & 0.878 & +0.014 [+0.005, +0.022] \\
\bottomrule
\end{tabular}
\end{table*}

%% file: main.bbl
\begin{thebibliography}{10}
\providecommand{\url}[1]{#1}
\csname url@samestyle\endcsname
\providecommand{\newblock}{\relax}
\providecommand{\bibinfo}[2]{#2}
\providecommand{\BIBentrySTDinterwordspacing}{\spaceskip=0pt\relax}
\providecommand{\BIBentryALTinterwordstretchfactor}{4}
\providecommand{\BIBentryALTinterwordspacing}{\spaceskip=\fontdimen2\font plus
\BIBentryALTinterwordstretchfactor\fontdimen3\font minus
  \fontdimen4\font\relax}
\providecommand{\BIBforeignlanguage}[2]{{%
\expandafter\ifx\csname l@#1\endcsname\relax
\typeout{** WARNING: IEEEtran.bst: No hyphenation pattern has been}%
\typeout{** loaded for the language `#1'. Using the pattern for}%
\typeout{** the default language instead.}%
\else
\language=\csname l@#1\endcsname
\fi
#2}}
\providecommand{\BIBdecl}{\relax}
\BIBdecl

\bibitem{pickhardt2022review}
P.~J. Pickhardt, ``Value-added opportunistic {CT} screening: State of the
  art,'' \emph{Radiology}, vol. 303, no.~2, pp. 241--254, 2022.

\bibitem{pickhardt2020lancet}
P.~J. Pickhardt \emph{et~al.}, ``Automated {CT} biomarkers for opportunistic
  prediction of future cardiovascular events and mortality in an asymptomatic
  screening population: a retrospective cohort study,'' \emph{Lancet Digit.
  Health}, vol.~2, no.~4, pp. e192--e200, 2020.

\bibitem{lu2019mortality}
M.~T. Lu \emph{et~al.}, ``Deep learning to assess long-term mortality from
  chest radiographs,'' \emph{JAMA Netw. Open}, vol.~2, no.~7, p. e197416, 2019.

\bibitem{mikhael2023sybil}
P.~G. Mikhael \emph{et~al.}, ``{Sybil}: A validated deep learning model to
  predict future lung cancer risk from a single low-dose chest computed
  tomography,'' \emph{J. Clin. Oncol.}, vol.~41, no.~12, pp. 2191--2200, 2023.

\bibitem{blankemeier2026merlin}
L.~Blankemeier \emph{et~al.}, ``{Merlin}: a computed tomography
  vision–language foundation model and dataset,'' \emph{Nature}, vol. 652,
  no. 8112, pp. 1318--1328, 2026.

\bibitem{collins2024tripodai}
G.~S. Collins \emph{et~al.}, ``{TRIPOD}+{AI} statement: updated guidance for
  reporting clinical prediction models that use regression or machine learning
  methods,'' \emph{BMJ}, vol. 385, p. e078378, 2024.

\bibitem{liu2024hip}
D.~Liu \emph{et~al.}, ``Fully automated {CT} imaging biomarkers for
  opportunistic prediction of future hip fractures,'' \emph{Br. J. Radiol.},
  vol.~97, no. 1156, pp. 770--778, 2024.

\bibitem{tallam2022dm}
H.~Tallam \emph{et~al.}, ``Fully automated abdominal {CT} biomarkers for type 2
  diabetes using deep learning,'' \emph{Radiology}, vol. 304, no.~1, pp.
  85--95, 2022.

\bibitem{pyrros2023dm}
A.~Pyrros \emph{et~al.}, ``Opportunistic detection of type 2 diabetes using
  deep learning from frontal chest radiographs,'' \emph{Nat. Commun.}, vol.~14,
  no.~1, p. 4039, 2023.

\bibitem{zhou2023retfound}
Y.~Zhou \emph{et~al.}, ``A foundation model for generalizable disease detection
  from retinal images,'' \emph{Nature}, vol. 622, no. 7981, pp. 156--163, 2023.

\bibitem{zambrano2023ihd}
J.~M. Zambrano~Chaves \emph{et~al.}, ``Opportunistic assessment of ischemic
  heart disease risk using abdominopelvic computed tomography and medical
  record data: a multimodal explainable artificial intelligence approach,''
  \emph{Sci. Rep.}, vol.~13, no.~1, p. 21034, 2023.

\bibitem{blankemeier2022opportunistic}
L.~Blankemeier \emph{et~al.}, ``Opportunistic incidence prediction of multiple
  chronic diseases from abdominal {CT} imaging using multi-task learning,'' in
  \emph{Medical Image Computing and Computer Assisted Intervention – MICCAI
  2022}.\hskip 1em plus 0.5em minus 0.4em\relax Springer Nature Switzerland,
  2022, pp. 309--318.

\bibitem{le2025pdacreports}
D.~Le \emph{et~al.}, ``Opportunistic screening for pancreatic cancer using
  computed tomography imaging and radiology reports,'' arXiv preprint
  arXiv:2504.00232 (AMIA 2025 Annual Symposium), 2025.

\bibitem{radford2021clip}
A.~Radford \emph{et~al.}, ``Learning transferable visual models from natural
  language supervision,'' in \emph{Proc. 38th Int. Conf. Mach. Learn. (ICML)},
  ser. Proc. Mach. Learn. Res., vol. 139, 2021, pp. 8748--8763.

\bibitem{hamamci2026ctclip}
I.~E. Hamamci \emph{et~al.}, ``Generalist foundation models from a multimodal
  dataset for {3D} computed tomography,'' \emph{Nat. Biomed. Eng.}, vol.~10,
  no.~8, pp. 1610--1628, 2026.

\bibitem{wu2025radfm}
C.~Wu \emph{et~al.}, ``Towards generalist foundation model for radiology by
  leveraging web-scale {2D}\&{3D} medical data,'' \emph{Nat. Commun.}, vol.~16,
  no.~1, p. 7866, 2025.

\bibitem{pai2025ctfm}
S.~Pai \emph{et~al.}, ``Vision foundation models for computed tomography,''
  arXiv preprint arXiv:2501.09001, 2025.

\bibitem{niu2025m3fm}
C.~Niu \emph{et~al.}, ``Medical multimodal multitask foundation model for lung
  cancer screening,'' \emph{Nat. Commun.}, vol.~16, no.~1, p. 1523, 2025.

\bibitem{agrawal2025pillar0}
K.~K. Agrawal \emph{et~al.}, ``Pillar-0: A new frontier for radiology
  foundation models,'' arXiv preprint arXiv:2511.17803, 2025.

\bibitem{kumar2022finetuning}
A.~Kumar \emph{et~al.}, ``Fine-tuning can distort pretrained features and
  underperform out-of-distribution,'' arXiv preprint arXiv:2202.10054, 2022.

\bibitem{li2026greenrfm}
Y.~Li \emph{et~al.}, ``{GreenRFM}: Learning a resource-efficient radiology
  vision-language foundation model via supervision-centric pre-training,''
  arXiv preprint arXiv:2603.06467, 2026.

\bibitem{huang2020review}
S.-C. Huang \emph{et~al.}, ``Fusion of medical imaging and electronic health
  records using deep learning: a systematic review and implementation
  guidelines,'' \emph{npj Digit. Med.}, vol.~3, no.~1, p. 136, 2020.

\bibitem{huang2020pe}
------, ``Multimodal fusion with deep neural networks for leveraging {CT}
  imaging and electronic health record: a case-study in pulmonary embolism
  detection,'' \emph{Sci. Rep.}, vol.~10, no.~1, p. 22147, 2020.

\bibitem{soenksen2022haim}
L.~R. Soenksen \emph{et~al.}, ``Integrated multimodal artificial intelligence
  framework for healthcare applications,'' \emph{npj Digit. Med.}, vol.~5,
  no.~1, p. 149, 2022.

\bibitem{huang2023inspect}
S.-C. Huang \emph{et~al.}, ``{INSPECT}: A multimodal dataset for patient
  outcome prediction of pulmonary embolisms,'' in \emph{Adv. Neural Inf.
  Process. Syst. (NeurIPS), Datasets and Benchmarks Track}, vol.~36, 2023.

\bibitem{arevalo2017gmu}
J.~Arevalo \emph{et~al.}, ``Gated multimodal units for information fusion,''
  arXiv preprint arXiv:1702.01992, 2017.

\bibitem{adams2023gpt4}
L.~C. Adams \emph{et~al.}, ``Leveraging {GPT}-4 for post hoc transformation of
  free-text radiology reports into structured reporting: A multilingual
  feasibility study,'' \emph{Radiology}, vol. 307, no.~4, p. e230725, 2023.

\bibitem{leguellec2024llm}
B.~Le~Guellec \emph{et~al.}, ``Performance of an open-source large language
  model in extracting information from free-text radiology reports,''
  \emph{Radiol. Artif. Intell.}, vol.~6, no.~4, p. e230364, 2024.

\bibitem{woznicki2024onprem}
P.~Woźnicki \emph{et~al.}, ``Automatic structuring of radiology reports with
  on-premise open-source large language models,'' \emph{Eur. Radiol.}, vol.~35,
  no.~4, pp. 2018--2029, 2024.

\bibitem{reichenpfader2024review}
D.~Reichenpfader, H.~Müller, and K.~Denecke, ``A scoping review of large
  language model based approaches for information extraction from radiology
  reports,'' \emph{npj Digit. Med.}, vol.~7, no.~1, p. 222, 2024.

\bibitem{lin2024icu}
M.~Lin \emph{et~al.}, ``An empirical study of using radiology reports and
  images to improve intensive care unit mortality prediction,'' \emph{JAMIA
  Open}, vol.~8, no.~1, p. ooae137, 2024.

\bibitem{bassi2026merlinplus}
P.~R. A.~S. Bassi \emph{et~al.}, ``{Merlin} {Plus}: A large-scale,
  multi-cancer, image-mask-report dataset,'' in \emph{Medical Image Computing
  and Computer Assisted Intervention – MICCAI 2026}.\hskip 1em plus 0.5em
  minus 0.4em\relax Springer Nature Switzerland, 2026, pp. 194--204.

\bibitem{carreira2017i3d}
J.~Carreira and A.~Zisserman, ``Quo vadis, action recognition? a new model and
  the {Kinetics} dataset,'' in \emph{2017 IEEE Conference on Computer Vision
  and Pattern Recognition (CVPR)}.\hskip 1em plus 0.5em minus 0.4em\relax IEEE,
  2017, pp. 4724--4733.

\bibitem{he2016resnet}
K.~He \emph{et~al.}, ``Deep residual learning for image recognition,'' in
  \emph{2016 IEEE Conference on Computer Vision and Pattern Recognition
  (CVPR)}.\hskip 1em plus 0.5em minus 0.4em\relax IEEE, 2016, pp. 770--778.

\bibitem{li2023longformer}
Y.~Li \emph{et~al.}, ``A comparative study of pretrained language models for
  long clinical text,'' \emph{J. Am. Med. Inform. Assoc.}, vol.~30, no.~2, pp.
  340--347, 2023.

\bibitem{qwen2025qwen3}
A.~Yang \emph{et~al.}, ``{Qwen3} technical report,'' arXiv preprint
  arXiv:2505.09388, 2025.

\bibitem{wasserthal2023totalseg}
J.~Wasserthal \emph{et~al.}, ``{TotalSegmentator}: Robust segmentation of 104
  anatomic structures in {CT} images,'' \emph{Radiol. Artif. Intell.}, vol.~5,
  no.~5, p. e230024, 2023.

\bibitem{ke2017lightgbm}
G.~Ke \emph{et~al.}, ``{LightGBM}: A highly efficient gradient boosting
  decision tree,'' in \emph{Adv. Neural Inf. Process. Syst. (NeurIPS)},
  vol.~30, 2017.

\bibitem{qu2025tabicl}
J.~Qu \emph{et~al.}, ``{TabICL}: A tabular foundation model for in-context
  learning on large data,'' in \emph{Proc. 42nd Int. Conf. Mach. Learn.
  (ICML)}, ser. Proc. Mach. Learn. Res., vol. 267, 2025, pp. 50\,817--50\,847.

\bibitem{vaswani2017attention}
A.~Vaswani \emph{et~al.}, ``Attention is all you need,'' in \emph{Adv. Neural
  Inf. Process. Syst. (NeurIPS)}, vol.~30, 2017.

\bibitem{delong1988}
E.~R. DeLong, D.~M. DeLong, and D.~L. Clarke-Pearson, ``Comparing the areas
  under two or more correlated receiver operating characteristic curves: A
  nonparametric approach,'' \emph{Biometrics}, vol.~44, no.~3, p. 837, 1988.

\bibitem{holm1979}
S.~Holm, ``A simple sequentially rejective multiple test procedure,''
  \emph{Scand. J. Statist.}, vol.~6, pp. 65--70, 1979.

\bibitem{mcclish1989pauc}
D.~K. McClish, ``Analyzing a portion of the {ROC} curve,'' \emph{Med. Decis.
  Making}, vol.~9, no.~3, pp. 190--195, 1989.

\bibitem{vancalster2019calibration}
B.~Van~Calster \emph{et~al.}, ``Calibration: the {Achilles} heel of predictive
  analytics,'' \emph{BMC Med.}, vol.~17, no.~1, p. 230, 2019.

\bibitem{youden1950}
W.~J. Youden, ``Index for rating diagnostic tests,'' \emph{Cancer}, vol.~3,
  no.~1, pp. 32--35, 1950.

\bibitem{vickers2006dca}
A.~J. Vickers and E.~B. Elkin, ``Decision curve analysis: A novel method for
  evaluating prediction models,'' \emph{Med. Decis. Making}, vol.~26, no.~6,
  pp. 565--574, 2006.

\bibitem{benjamini1995fdr}
Y.~Benjamini and Y.~Hochberg, ``Controlling the false discovery rate: A
  practical and powerful approach to multiple testing,'' \emph{J. R. Stat. Soc.
  B}, vol.~57, no.~1, pp. 289--300, 1995.

\bibitem{zhou2016cam}
B.~Zhou \emph{et~al.}, ``Learning deep features for discriminative
  localization,'' in \emph{2016 IEEE Conference on Computer Vision and Pattern
  Recognition (CVPR)}.\hskip 1em plus 0.5em minus 0.4em\relax IEEE, 2016, pp.
  2921--2929.

\bibitem{seyyedkalantari2021}
L.~Seyyed-Kalantari \emph{et~al.}, ``Underdiagnosis bias of artificial
  intelligence algorithms applied to chest radiographs in under-served patient
  populations,'' \emph{Nat. Med.}, vol.~27, no.~12, pp. 2176--2182, 2021.

\bibitem{varoquaux2022failures}
G.~Varoquaux and V.~Cheplygina, ``Machine learning for medical imaging:
  methodological failures and recommendations for the future,'' \emph{npj
  Digit. Med.}, vol.~5, no.~1, p.~48, 2022.

\bibitem{geirhos2020shortcut}
R.~Geirhos \emph{et~al.}, ``Shortcut learning in deep neural networks,''
  \emph{Nat. Mach. Intell.}, vol.~2, no.~11, pp. 665--673, 2020.

\bibitem{degrave2021covid}
A.~J. DeGrave, J.~D. Janizek, and S.-I. Lee, ``{AI} for radiographic {COVID}-19
  detection selects shortcuts over signal,'' \emph{Nat. Mach. Intell.}, vol.~3,
  no.~7, pp. 610--619, 2021.

\bibitem{vapnik2009lupi}
V.~Vapnik and A.~Vashist, ``A new learning paradigm: Learning using privileged
  information,'' \emph{Neural Netw.}, vol.~22, no. 5-6, pp. 544--557, 2009.

\end{thebibliography}
